%% file: main.tex
\documentclass[aps,
11pt,
prd,
superscriptaddress,
showpacs,
preprintnumbers,
nofootinbib,
floatfix,
notitlepage]{revtex4-1}

\input{preamble}

\begin{document}

\input{title}

\input{introduction}

\input{analytic}

\input{tensor_networks}

\input{quantum_hardware}

\input{conclusion}

\bibliography{bibi}

\end{document}

%% file: preamble.tex
\usepackage[utf8]{inputenc}
\usepackage{graphicx}
\usepackage[dvipsnames]{xcolor}
\usepackage{amsthm, amsfonts, amsmath, mathrsfs, bm}
\usepackage{bbm}
\usepackage{slashed}
\usepackage{physics}
\usepackage{xspace}
\usepackage[caption=false]{subfig}

\usepackage{orcidlink}
\usepackage{comment}
\usepackage{glossaries}
\usepackage{quantikz}
\usepackage{braket}
\setacronymstyle{long-short}
\glsdisablehyper

\usepackage{hyperref}
\hypersetup{colorlinks=true,
    linkcolor=magenta,
    citecolor=blue,
    urlcolor=cyan,
    pdfpagemode=FullScreen,}

\usepackage{fullpage}
\usepackage{physics2}
\usephysicsmodule{ab}
\usephysicsmodule{braket}
\usepackage{bm}
\usepackage{amsmath}
\usepackage{amssymb}
\usepackage{faktor}
\newcommand{\Mc}{\mathcal{M}}
\newcommand{\Kc}{\mathcal{K}}

\usepackage{soul,color}
\definecolor{chromeyellow}{rgb}{1.0, 0.65, 0.0}
\definecolor{DodgeBlue}{rgb}{0.118, 0.565,1.000}
\definecolor{asparagus}{rgb}{0.53, 0.66, 0.42}
\definecolor{cadmiumgreen}{rgb}{0.0, 0.42, 0.24}

\definecolor{jlab_red}{RGB}{192,39,45}
\definecolor{jlab_orange}{RGB}{249,102,0}
\definecolor{jlab_blue}{RGB}{47,122,121}
\definecolor{jlab_green}{RGB}{65,125,10}
\definecolor{bobcat_green}{RGB}{2,66,48}
\definecolor{lbl_burgandy}{RGB}{103,46,69}
\definecolor{lbl_red}{RGB}{224,78,57}

\usepackage{mfirstuc} 
\newcommand{\addReviewer}[2]{
  \expandafter\newcommand\csname #1\endcsname[1]{{\sf \color{#2} {#1}:\,##1}}
  \expandafter\newcommand\csname #1cor\endcsname[2]{{\color{#2} {#1}:\,\st{##1}{\sf ##2}}}
  \expandafter\newcommand\csname #1color\endcsname{#2}
}

\addReviewer{ib}{jlab_green}
\addReviewer{rb}{jlab_blue}
\addReviewer{ac}{jlab_orange}
\addReviewer{er}{jlab_red}
\addReviewer{trr}{ForestGreen}
\addReviewer{awl}{lbl_red}

\newacronym{pionless}{EFT$_\slashed \pi$}{pionless effective field theory}
\newacronym{eft}{EFT}{effective field theory}
\newacronym{lec}{LEC}{low energy coefficient}
\newacronym{qed}{QED}{quantum electrodynamics}
\newacronym{qcd}{QCD}{quantum chromodynamics}
\newacronym{nrqed}{NRQED}{nonrelativistic QED}
\newacronym{vnrqed}{vNRQED}{velocity NRQED}
\newacronym{nrqcd}{NRQCD}{nonrelativistic QCD}
\newacronym{ChiPT}{\ensuremath{\chi}PT}{chiral perturbation theory}
\newacronym{ChiEFT}{\ensuremath{\chi}EFT}{chiral effective field theory}
\newacronym{BSM}{BSM}{Beyond the Standard Model}
\newacronym{NN}{\ensuremath{N\!N}\xspace}{nucleon-nucleon}
\newacronym{vRG}{vRG}{velocity renormalization group}
\newacronym{lo}{LO\ensuremath{_\slashed \pi}}{leading order}
\newacronym{nlo}{\ensuremath{\text{NLO}_{\slashed \pi}}}{next-to-leading order}
\newacronym{n2lo}{\ensuremath{\text{N}^2\text{LO}_{\slashed \pi}}}{next-to-next-to-leading order}
\newacronym{n3lo}{\ensuremath{\text{N}^3\text{LO}_{\slashed \pi}}}{next-to-next-to-next-to-leading order}
\newacronym{n4lo}{\ensuremath{\text{N}^4\text{LO}}}{next-to-next-to-next-to-next-to-leading order}
\newacronym{dimreg}{DimReg}{dimensional regularization}
\newacronym{av18}{AV18}{Argonne \ensuremath{v18}}
\newacronym{LLalpha}{\ensuremath{\text{LL}_\alpha}}{leading-logarithm-in \ensuremath{\alpha}}
\newacronym{NLLalpha}{\ensuremath{\text{NLL}_\alpha}}{next-to-leading-logarithm-in \ensuremath{\alpha}}
\newacronym{PDS}{PDS}{Power Divergence Subtraction}
\newacronym{BBN}{BBN}{big bang nucleosynthesis}

\newcommand{\calD}{\ensuremath{\mathcal{D}}}

\newcommand{\calM}{\ensuremath{\mathcal{M}}}

\newcommand{\1}{\mathbbm{1}}

\usepackage{ulem}
\newcommand\redsout{\bgroup\markoverwith{\textcolor{red}{\rule[0.5ex]{2pt}{1.4pt}}}\ULon}

\renewcommand{\emph}[1]{\textit{#1}}

\DeclareUnicodeCharacter{03D5}{\ensuremath{\varphi}}

%% file: title.tex
\newcommand{\nersc}{NERSC, Lawrence Berkeley National Laboratory, Berkeley, CA 94720, USA}

\newcommand{\ucb}{Department of Physics, University of California, Berkeley, CA 94720, USA}

\newcommand{\lbnl}{Nuclear Science Division, Lawrence Berkeley National Laboratory, Berkeley, CA 94720, USA}

\newcommand{\lbnlCS}{Applied Math and Computational Research Division, Lawrence Berkeley National Laboratory, Berkeley, CA 94720, USA}

\newcommand{\umd}{Department of Physics, Maryland Center for Fundamental Physics, and Joint Center for Quantum Information and Computer Science, University of Maryland, College Park, MD 20742, USA}
\newcommand{\lbnlphys}{Physics Division,
Lawrence Berkeley National Laboratory, Berkeley,
CA 94720, USA}


\title{
Quantum computation of $NN$ scattering in 1+1D \`a la RESOs
}

\author{Ivan M. Burbano \,\orcidlink{0000-0002-3792-1773}}
\email{iburbano@umd.edu}
\affiliation{\umd}

\author{Anthony N. Ciavarella\,\orcidlink{0000-0003-3918-4110}}
\email{anciavarella@lbl.gov}
\affiliation{\lbnlCS}

\author{Thomas R.~Richardson\,\orcidlink{0000-0001-6314-7518}}
\email{thomas.richardson@berkeley.edu}
\affiliation{\ucb}
\affiliation{\lbnl}

\author{Ermal Rrapaj\,\orcidlink{0000-0002-3222-7010}}
\email{ermalrrapaj@lbl.gov}
\affiliation{\nersc}

\author{Ra\'ul A. Brice\~no\,\orcidlink{0000-0003-1109-1473}}
\email[e-mail: ]{rbriceno@berkeley.edu}
\affiliation{\ucb}
\affiliation{\lbnl}

\author{Andr\'{e}~Walker-Loud\,\orcidlink{0000-0002-4686-3667}}
\email{walkloud@lbl.gov}
\affiliation{\lbnl}
\affiliation{\ucb}

\date{\today}
\begin{abstract}
We present a detailed account of the first implementation of real-time estimators for scattering observables (RESOs) on quantum hardware, whose results were previously presented in Ref.~\cite{Briceno:2026hbx}. We study a one-dimensional analog of the pionless effective field theory of nucleons, tuned to introduce a bound deuteron state.
The theory is placed in a discretized periodic finite volume, allowing for an efficient representation of the Hamiltonian that is amenable to simulating real-time evolution in terms of a circuit acting on qubits.
After Trotterizing the time-evolution operator, we evaluate real-time correlators of this theory using IBM's quantum computer.
The calculation is performed for a range of volumes requiring up to 109 qubits.
After Fourier transforming the spacetime correlators and averaging over three total momenta, we obtain physical scattering amplitudes from the ratio of the real and imaginary parts of the correlator. 
The results are benchmarked with analytic and classical computing determinations of these correlation functions using the same regulators. The quantum hardware results agree with the continuum results in the kinematic region where discretization and Trotterization errors are expected to be within 25\%. 

\end{abstract}
\maketitle

%% file: introduction.tex
\section{Introduction}
\label{sec:intro}

Hadronic scattering amplitudes and matrix elements of external currents play a central role in the broad nuclear and particle physics experimental program.
In particular, they encode information regarding the hadron spectrum \cite{Briceno:2017max, Lebed:2016hpi} and provide access to response functions that describe the internal structure of hadronic states \cite{Accardi:2012qut,AbdulKhalek:2022hcn}.
These building blocks are fundamental input for precision tests of the Standard Model across a wide range of energies, from long-baseline neutrino experiments~\cite{DUNE:2016hlj,DUNE:2020fgq} to searches for neutrinoless double-$\beta$ decay~\cite{LEGEND:2021bnm,CUPID:2019imh,KamLAND-Zen:2024eml,GERDA:2020xhi}.

Our ability to study such amplitudes directly from the Standard Model is limited by the non-perturbative nature of the fundamental theory of quarks and gluons, quantum chromodynamics (QCD).
Presently, lattice simulations constitute the only systematic way to study strongly interacting theories like QCD.
In this approach, time is imaginary and spacetime is placed on a grid, which leads to a Euclidean statistical lattice theory.
Correlation functions in this theory are then obtained through Monte Carlo sampling of the path integral.
While this construction offers arguably the only rigorous definition of a quantum field theory, it prohibits the direct extraction of scattering observables for two important reasons.
First, scattering amplitudes are naturally defined by real-time correlation functions followed by the Lehmann-Symanzik-Zimmermann (LSZ) reduction, while the traditional lattice theory is formulated in imaginary time.
Second, to simulate the theory, it is placed in a finite spatial volume in which there are no asymptotic states.
Together, these facts suggest that obtaining scattering observables from a lattice theory requires an analytic continuation to real time (or Minkowski space) and an extrapolation to the infinite volume.
However, it is worth pointing out that Euclidean correlators do provide access to scattering amplitudes at threshold in the infinite volume limit~\cite{Maiani:1990ca,Bruno:2020kyl}.
Despite these challenges, modern lattice QCD calculations can access an increasingly large number of scattering observables~\cite{Wilson:2014cna,Dudek:2016cru,Woss:2020ayi,
Boyle:2024hvv, PitangaLachini:2026lyd, Mai:2018djl,Hansen:2020otl, 
Dawid:2025zxc,Yan:2025mdm,Yan:2024gwp} by making use of non-perturbative formalisms that map finite-volume few-body quantities to the desired infinite-volume scattering quantity~\cite{Luscher:1985dn,Luscher:1986pf,Luscher:1990ux,
Kim:2005gf,Briceno:2014oea,Hansen:2014eka,Hansen:2015zga,Mai:2017bge,Doring:2018xxx,Jackura:2022gib, Raposo:2025dkb}. 
For reviews on these topics, we point the reader to Refs.~\cite{Briceno:2017max,Hansen:2019nir,Mai:2021lwb,Bulava:2022ovd}.
Still, these mappings rapidly grow in complexity along with the system being studied, e.g., with the number of open channels, on-shell particles, and external currents, and could be the largest impediment for future lattice calculations.

Quantum computers offer a complementary tool to study strongly coupled systems on lattices that circumvents the first problem, since they allow for direct real-time evolution. Steady progress in the size and fidelity of quantum processors~\cite{Bauer:2022hpo,osti_2588210,doi:10.1126/science.adz8659} has made it possible to begin testing this capability on existing devices.
This in turn has resulted in rapid growth of the quantum computing
community, which has developed broad roadmaps for quantum simulations in
nuclear and high-energy physics~\cite{Davoudi:2021ney,Bauer:2022hpo,Davoudi:2022bnl,Catterall:2022wjq,Humble:2022klb,Humble:2022vtm,Beck:2023xhh,DiMeglio:2023nsa,Banuls:2019bmf,Halimeh:2025vvp,Davoudi:2025kxb,Bauer:2025nzf,Bauer:2026rvd}
together with concrete advances in
digitization~\cite{Klco:2018zqz,Hackett:2018cel,Alexandru:2019nsa,Singh:2019uwd,Bhattacharya:2020gpm,
Kurkcuoglu:2021dnw,Carena:2021ltu,Singh:2019jog,Caspar:2022llo,Hartung:2022hoz,Ji:2022qvr,
Gustafson:2022xdt,Alexandru:2022son,Jakobs:2023lpp,Gustafson:2023kvd,DAndrea:2023qnr,
Garofalo:2023zkd,Alexandru:2023qzd,Assi:2024pdn,Gustafson:2024kym,Liu:2023lsr,Majcen:2025aij,
Jakobs:2025rvz,Ciavarella:2025bsg,Ciavarella:2025tdl,Chandrasekharan:2025smw,Chandrasekharan:2025pil,
Siew:2025thj,Siew:2026fax},
gauge-theory encodings~\cite{Byrnes:2005qx,Banuls:2017ena,Stryker:2018efp,Lewis:2019wfx,Lamm:2019bik,Zohar:2019ygc,
Raychowdhury:2018osk,Raychowdhury:2019iki,Klco:2019evd,Ciavarella:2021nmj,
Bauer:2021gek,Kan:2021nyu,Kan:2021xfc,Alam:2021uuq,Kane:2022ejm,Grabowska:2022uos,
Farrell:2022wyt,Davoudi:2022xmb,Ciavarella:2023mfc,Muller:2023nnk,Hayata:2023bgh,Zache:2023dko,
Zache:2023cfj,Kadam:2022ipf,Kavaki:2024ijd,Ciavarella:2024fzw,Kadam:2024ifg,
Burbano:2024uvn,Grabowska:2024emw,Fontana:2024rux,Halimeh:2024bth,Froland:2025bqf,
Hanada:2025goy,Illa:2025dou,Balaji:2025afl,Kadam:2025trs,Modi:2026syn,Yao:2026rya,
Draper:2026bcj,Lewis:2026ync,Rhodes:2026atz},
state preparation~\cite{Moosavian:2019rxg,Yamamoto:2019doq,Choi:2020pdg,Harmalkar:2020mpd,
Bauer:2021sgi,Ciavarella:2021lel,Liu:2021otn,Zhang:2021bjq,Robin:2023pgi,Farrell:2023fgd,
Guo:2024tnb,Li:2024lrl,Davoudi:2024wyv,Gustafson:2024bww,Gupta:2025xti,Balaji:2025yua,
Gaz:2025ptu,Farrell:2025nkx,Surace:2026rtg,Morgavi:2026elf,Farrell:2026uac,Yamanaka:2026opq,
Schneider:2026ncu},
real-time dynamics~\cite{Martinez:2016yna,Klco:2018kyo,Yang:2020yer,
Atas:2021ext,Nguyen:2021hyk,Zhou:2021kdl,Mendicelli:2022ntz,
Mueller:2022xbg,Farrell:2022vyh,Atas:2022dqm,Mildenberger:2022jqr,Charles:2023zbl,
Zhang:2023hzr,Angelides:2023noe,Farrell:2024fit,
Zhu:2024dvz,De:2024smi,Cochran:2024rwe,Gyawali:2024hrz,Turro:2024pxu,
Than:2024zaj,Ciavarella:2024lsp,Alexandrou:2025vaj,Cobos:2025krn,
Davoudi:2025rdv,Schuhmacher:2025ehh,Chernyshev:2025lil,Crippa:2024hso,
Hayata:2026rmv,Chen:2026tvd,Gandon:2026das,Joshi:2026hfe,Xu:2026ibi,
John:2026gut,Ciavarella:2026tau,Sukeno:2026vjm,Cogburn:2026aqy},
observable construction~\cite{Klco:2019yrb,Ciavarella:2020vqm,Cohen:2021imf,Bauer:2021gup,Ciavarella:2022zhe,Yao:2022eqm,
Mueller:2022xbg,Turro:2024pxu,Kiss:2024foh,Farrell:2024mgu,Florio:2024aix,Wang:2025ojn,
Chen:2025zeh,Illa:2025njz,Li:2025sgo,Barata:2025hgx,Bringewatt:2025mzt,Zemlevskiy:2026kpc,
Guo:2026snq,VanGoffrier:2026czm,Simonyan:2026mbf,Dougherty:2026ktj,Kemper:2026iaf,Zou:2026cfk},
and error correction / mitigation~\cite{Viola:1998jx,Viola:1998gg,Knill:2004vlm,Wallman:2015uzh,Faist:2019ahr,Nachman:2019zfw,
He:2020udd,Urbanek:2021oej,Halimeh:2021lnv,Halimeh:2021vzf,Berg:2020ibi,Pascuzzi:2021mhw,
Halimeh:2022mct,ARahman:2022tkr,Rajput:2021trn,Gustafson:2023swx,Chen:2022dox,Bombin:2023dyc,
Parks:2022kdb,Carena:2024dzu,Ballini:2024qmr,Spagnoli:2024mib,Yao:2025cxs,DePaciani:2025uzj,
Froland:2026tfx,Froland:2026rzt,Dasu:2026dwm,Computing:2026qlj,Stavisskii:2026qwx,Lee:2026qao}.
One notable application of quantum computers for nuclear and high-energy physics is as a tool for determining scattering observables using real-time evolution. Indeed, there are already several efforts aimed at accessing scattering amplitudes using real-time methods on quantum computers.
One class of proposals uses wavepacket states \cite{Jordan:2012xnu,Jordan:2011ci,Jordan:2014tma,Preskill:2018fag}.
This requires preparing wavepacket states and performing a real-time simulation of the dynamics~\cite{Jordan:2012xnu,Jordan:2011ci,Jordan:2014tma,Bennewitz:2025nhz,Davoudi:2025rdv,
Davoudi:2024wyv,Jaiswal:2024nqn,Morgavi:2026elf,Surace:2026rtg,Farrell:2025nkx,
Chai:2025kbi,Gustafson:2021imb,Belyansky:2023rgh,Chai:2023qpq,Su:2024uuc,
Farrell:2024fit,Zemlevskiy:2024vxt,Abel:2025zxb,Ingoldby:2025bdb,Chai:2025qhf}.
This has been used to simulate both elastic scattering~\cite{Gustafson:2019mpk,Gustafson:2021imb,Parks:2022kdb,Belyansky:2023rgh,Chai:2023qpq,
Zemlevskiy:2024vxt,Chai:2025kbi,Chai:2025qhf,Davoudi:2025rdv,Joshi:2025rha,
Jha:2024jan,Zemlevskiy:2026kpc} and inelastic scattering~\cite{Bennewitz:2025nhz,Belyansky:2023rgh,Farrell:2025nkx,Surace:2026rtg,Ingoldby:2025bdb,
Schuhmacher:2025ehh,Chai:2025qhf,Wang:2025ocn,Jha:2024jan,Zemlevskiy:2026kpc,
Artiaco:2025qqq,Barata:2025hgx,Farrell:2024mgu,Li:2025sgo,Su:2024uuc,Xiang:2025qhq,Gao:2026qhk}.

Another class of proposals for obtaining scattering observables from quantum computers is based on correlation function methods \cite{Briceno:2020rar,Briceno:2023xcm,Carrillo:2024chu,Burbano:2025pef, Ciavarella:2020vqm, Guo:2025vgk, Guo:2026nuc, Guo:2026qkx}.
Among these proposals, \textit{Real-time Estimators for Scattering Observables} (RESOs) \cite{Briceno:2020rar,Briceno:2023xcm,Carrillo:2024chu,Burbano:2025pef} stands out because it provides a way to compute scattering amplitudes and matrix elements within a unified formalism.
RESOs was originally developed to address the second issue discussed above, which is equally present for calculations on classical and quantum hardware: a theory defined in a finite volume has no asymptotic scattering states.

The key idea is to replace the asymptotic limits by regulated, energy-dependent quantities built from finite-volume real-time correlators, which approach the infinite-volume observable with corrections that are exponentially suppressed with the infrared regulators~\cite{Burbano:2025pef}.
Specifically, the proposal follows a few well-defined steps.
First, a real-time position space correlation function is computed. 
Second, the correlation function is Fourier transformed from position and time space to momentum and energy space.
A key part of this step is the introduction of a finite imaginary piece in the energy,
$E+i\epsilon$ with $E$ and $\epsilon\in\mathbb{R}$.
Typically in quantum field theory calculations, $\epsilon\rightarrow0$ after the external states have been `amputated' with the LSZ reduction.
However, in numerical implementations of such calculations, the amputation process must be handled carefully.  By keeping $\epsilon$ finite, the poles associated with these asymptotic states going on shell are regulated.  Utilizing this regularization and systematically controlling it is central to the RESOs prescription.
Third, finite-volume correlation functions that correspond to similar infinite-volume kinematics are averaged over, reducing systematic uncertainties associated with finite-volume distortions. 
Finally, some classes of correlation functions require an explicit implementation of the LSZ reduction, which was show in Ref.~\cite{Carrillo:2024chu} to not be obstructed by finite volume or finite time evolution.
Altogether, this pipeline ensures that, at fixed $\epsilon$, the finite-volume estimator converges to its infinite-volume counterpart exponentially quickly in $\epsilon L$ and $\epsilon T$, where $T$ is the full time being evolved. Furthermore, it is also assured that the target observable is recovered in the ordered limit $L, T\to\infty$ followed by $\epsilon\to0$~\cite{Burbano:2025pef, Carrillo:2024chu}.

In Ref.~\cite{Briceno:2026hbx}, we reported the first RESOs calculation on quantum hardware. In this work, we present that calculation in detail, together with the analytic and classical benchmarks that support it. We implement the RESOs framework in a $1+1$ dimensional theory of spin-1/2 fermions with a contact interaction.
The theory has relatively broad appeal despite its simplicity because it serves as a toy model for very low-energy nuclear interactions in the spirit of pionless effective field theory (EFT) while it is also useful for ultracold atoms and strongly correlated electrons in 1D materials.
In Sec.~\ref{sec:analytic_results}, we provide an analytic solution of the two-particle scattering amplitude in both the infinite and finite volumes.
Then in Sec.~\ref{sec:tensor} we approach the problem with exact diagonalization and tensor networks to benchmark the quantum hardware results, which are presented in Sec.~\ref{sec:quantum}, along with the circuits and error-mitigation strategy. In Sec.~\ref{sec:conclusion}, we conclude.

%% file: analytic.tex
\section{Analytic results}
\label{sec:analytic_results}

\begin{figure}
    \centering
    \includegraphics[width=0.95\linewidth]{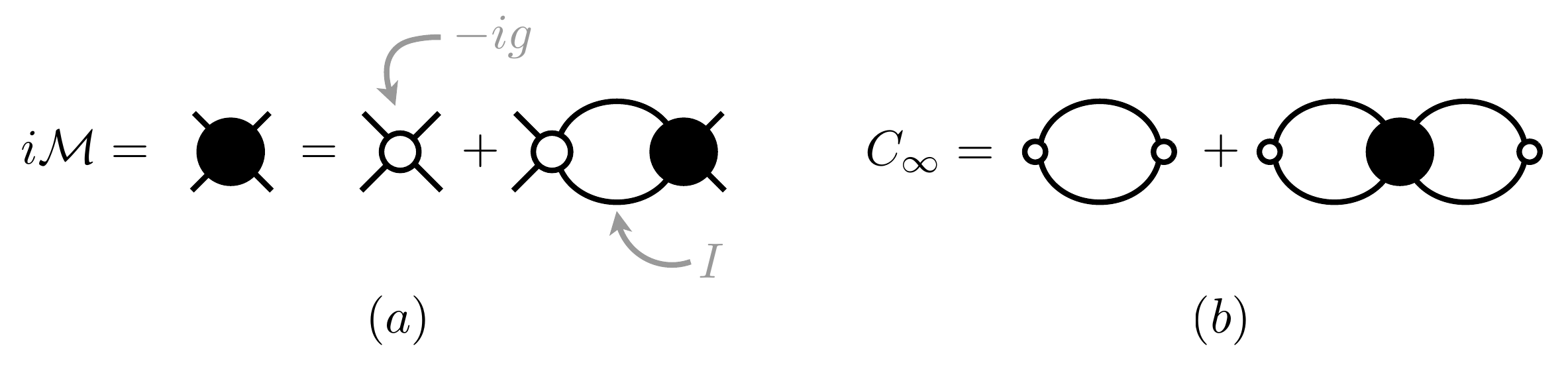}
    \caption{ Shown are the diagrammatic representation for ($a$) the purely hadronic scattering amplitude, $\Mc$, defined in Eq.~\eqref{eq:EFT_amp}, and ($b$) the infinite-volume continuum correlation function, defined in Eq.~\eqref{eq:cont_corr}. These are defined in terms of the coupling $g$ appearing in the Lagrangian, Eq.~\eqref{eq:lagrangian}, and the two-particle bubble diagram, $I$, defined in Eq.~\eqref{eq:cont_bubble}. The lattice analogues of these, $\Mc_L$ and $C_L$ defined in Eqs.~\eqref{eq:Mc_EFT_latt} and \eqref{eq:latt_CL}, respectively, have identical diagrammatic representations, with $g$ being replaced with $a_tV(a)$ and $I$ being replaced with $I_L$, defined in Eq.~\eqref{eq:latt_bubble}. \label{fig:bubble}}
\end{figure}

In this section, 
key analytic results needed to cross-check and analyze the hardware results are presented. 
In Sec.~\ref{sec:Cont_anal}, the theory used in this study is defined, and the continuum, infinite-volume two-to-two scattering amplitude is derived.
In Sec.~\ref{sec:latt_anal}, we 
construct a discretized version of the theory in a finite spacetime
and then derive the corresponding observables. 
Finally, we show more broadly how scattering observables can be determined directly from the class of correlation functions studied in Sec.~\ref{sec:unitarity_corrs} by deriving the exact analytic structure of these correlators.

\subsection{Continuum theory in the infinite volume}
\label{sec:Cont_anal}
The Lagrangian density of the continuum, infinite-volume theory studied in this work is
\begin{equation}
    \mathcal{L}
    = \psi^\dagger_\sigma \left(i\partial_t+\frac{\nabla^2}{2m}\right)\psi_\sigma
    -g\,\psi^\dagger_\uparrow\psi^\dagger_\downarrow
    \psi_\downarrow\psi_\uparrow\, ,
    \label{eq:lagrangian}
\end{equation}
where $\psi_\sigma$ is an anticommuting spin-1/2 fermionic field with a spin component $\sigma$, and $m$ is the fermion mass.
Because this model is a lower-dimensional analog of pionless EFT in nuclear physics \cite{Kaplan:1996xu, Kaplan:1998tg, Kaplan:1998we, vanKolck:1998bw}, we will refer to the field as a ``nucleon".
We will work in $1+1$D; therefore, the four-fermion coupling denoted by $g$ is a dimensionless constant.

The two-to-two scattering amplitude of this theory can be solved exactly by summing so-called bubble diagrams shown in Fig.~\ref{fig:bubble}($a$) to all orders. 
For center-of-mass frame (CMF) energy $E^\star$, this leads to the two-body scattering amplitude~\cite{Kaplan:1998sz} 
\begin{equation}
    \Mc(E^\star)
    =-\frac{1}{\frac{1}{g}+iI(E^\star)}\, .
    \label{eq:Mc_EFT}
\end{equation}
The function $I(E^\star)$ is the bubble loop in 1+1 D,  
\begin{align}
    I(E^\star+i\epsilon) 
        &= i \int \frac{\dd{q}}{2 \pi} \frac{1}{E^\star - \frac{{q}^2}{m} + i \epsilon} \\
        &=-\frac{i}{2}\sqrt{-\frac{m}{E^\star+i\epsilon}}\, ,
        \label{eq:cont_bubble}
\end{align}
In the $\epsilon \to 0$ limit, one finds for $E^\star>0$, 
\begin{equation}
    \mathcal M(E^\star)
    =-\frac{2p^\star}{m}\,
    \frac{1}{\frac{2p^\star}{mg}+i}\, ,
    \label{eq:EFT_amp}
\end{equation}
where $p^\star = \sqrt{m E^\star}$.
Given the non-relativistic normalization considered here, one can show that unitarity requires the elastic amplitude in $1+1$ D~\footnote{This is in contrast to the more standard relativistic normalization (see, for example, Ref.~\cite{Briceno:2020rar}), where the scattering amplitude would be proportional to $4 E^\star p^\star$, as opposed to $2p^\star/m$. These different conventions can be derived by requiring that the discontinuity of the amplitude is fixed by the s-channel bubble diagram, which explicitly depends on the normalization of the states.
}
\begin{equation}
    \mathcal M(E^\star)
    =\frac{2p^\star}{m}\,
    \frac{1}{\cot\delta(E^\star)-i}\, .
    \label{eq:amp_phase_shift}
\end{equation}
Matching Eqs.~\eqref{eq:EFT_amp} and~\eqref{eq:amp_phase_shift} gives a prediction for the scattering phase shift of this theory,
\begin{equation}
    \frac{\cot\delta(E^\star)}{p^\star}=-\frac{2}{mg}\, .
    \label{eq:cot_delta_contact}
\end{equation}
Moreover, if $g < 0$ this theory supports a bound state.
In particular, the pole of the amplitude corresponding to the bound state occurs at 
\begin{equation}
    \label{eq:physical_binding}
    E_B^\star = -B = - \frac{m g^2}{4} \, ,
\end{equation}
where $B$ is the binding energy.
In the remainder of this work we will adopt $m = 940 \, {\rm MeV}$ and $g = -0.2$, which leads to $E_B^\star = -9.4 \, {\rm MeV}$.

As we will later see, extracting four-point amplitudes from the quantum hardware is challenging.
However, we can circumvent this for the time being by studying the two-point functions of composite operators.
Specifically, we can extract scattering amplitudes (or equivalently phase shifts) in this model through correlators built from the bilinear
\begin{equation}
    \calD_\infty(t, {x})=\psi_\downarrow(t, {x}) \psi_\uparrow(t, {x})\, .
\end{equation}
Fourier transforming the two-point function built from these operators leads to,
\begin{align}
    C_{\infty}(E^\star)
        & =  i \int_{-\infty}^\infty\dd{t} \int \dd{x} \,e^{iEt-i{ P}  { x}} \langle 0| \mathbb{T} \left\{ \calD_\infty(t, { x})\calD_\infty^\dagger(0) \right\} |0\rangle \nonumber \\
        & = i
        \int_0^\infty \dd{t}
        \int \dd{x} \,e^{iEt-i{ P}  { x}}
        \langle0|\calD_\infty(t, { x})\calD_\infty^\dagger(0)|0\rangle
        \nonumber\\
        &=\frac{i I(E^\star)}{1+igI(E^\star)}\, .
        \label{eq:cont_corr}
\end{align}
The first line of Eq.~\eqref{eq:cont_corr} contains the usual definition of the two-point function as a time-ordered product.
To obtain the second line, we expand the time-ordered product and make use of the fact that an annihilation operator acting on the vacuum vanishes, i.e., $\calD_\infty(t, x) \ket{0} = 0$.
The last line of Eq.~\eqref{eq:cont_corr} is obtained by summing the diagrams in Fig.~\ref{fig:bubble}($b$) to all orders.

From Eq.~\eqref{eq:Mc_EFT}, it is clear that this correlator is related to the amplitude according to 
\begin{equation}
    C_\infty(E^\star) = - \frac{i I(E^\star)}{g} \calM \, .
\end{equation}
Therefore, $C_\infty$ shares some of the same analytic features as $\calM$; in particular, they share the same bound-state pole and branch cut at threshold.
Furthermore, by using Eqs.~\eqref{eq:cont_bubble} and \eqref{eq:cot_delta_contact} we find 
\begin{equation}
    \cot\delta(E^\star)
    = - \frac{\operatorname{Im} C_{\infty}(E^\star)}
    {\operatorname{Re} C_{\infty}(E^\star)}
    \, .
    \label{eq:continuum_correlator_phase_shift}
\end{equation}
A more general construction of this relation based on unitarity and analyticity is contained in Subsec.~\ref{sec:unitarity_corrs}.

\subsection{Discretized theory in a finite volume}
\label{sec:latt_anal}
To study the theory described above on quantum hardware, we now turn to the Hamiltonian formulation of the theory on a lattice in a finite volume.
First, we discretize space as $x_n = n a$ with $n = 0, 1, 2, \ldots N_x - 1$ where $N_x$ denotes the spatial extent of the lattice.
Next, we introduce lattice annihilation operators according to
\begin{equation}
    \label{eq:lattice_annihilation_op}
    \psi_\sigma(t, x_n) = a^{-1/2} c_{n, \sigma}(t) \, ,
\end{equation}
and the creation operator $c^\dagger_{n, \sigma}(t)$ is given similarly by the Hermitian adjoint of Eq.~\eqref{eq:lattice_annihilation_op}.
We will impose periodic boundary conditions in the lattice model, which quantizes the allowed momenta $p$ to integer multiples of $2 \pi/L$ where $L = N_x a$ is the physical volume.
The Hamiltonian $H$ written in terms of these lattice operators is
\begin{equation}
    \label{eq:lattice_hamiltonian}
    \begin{split}
        a_t H & = \sum_{n, \sigma} 2 c^\dagger_{n, \sigma} c_{n, \sigma} - c^\dagger_{n+1, \sigma} c_{n, \sigma} - c^\dagger_{n, \sigma} c_{n+1, \sigma} \\
              & + a_t V(a) \sum_n c^\dagger_{n, \uparrow}c_{n, \uparrow} c^\dagger_{n, \downarrow} c_{n, \downarrow}  \, ,
    \end{split}
\end{equation}
where $a_t = 2ma^2$ is an effective temporal lattice spacing such that $a_t H$ is dimensionless.
The coupling $V(a)$ is defined such that $a V(a) \to g$ as $a \to 0$.

To connect the lattice model to the continuum theory, we need to establish a renormalization condition for $V(a)$.
In this particular theory, we can tune the coupling exactly to reproduce the bound state pole of the amputated four-point function $\calM_L(E, P=0)$ in the $L \to \infty$ limit, where $E$ and $P$ are the total energy and momenta, respectively.
Diagrammatically, this function is given by Fig.~\ref{fig:bubble}($a$),
\begin{align}
    \calM_L(E + i \epsilon, P = 0) = - \frac{a V(a)}{1 + i a V(a) I_L(E + i \epsilon, P)} \, ,
    \label{eq:Mc_EFT_latt}
\end{align}
where $I_L(E, P)$ is the finite-volume, lattice-regulated bubble integral to be defined below.
Reproducing the physical bound state pole requires
\begin{equation}
    \label{eq:renormalization_condition}
    a V(a) = \lim_{L \to \infty} \frac{i}{I_L(E_B^\star, P = 0)} \, .
\end{equation}

Now, we can find an explicit form for Eq.~\eqref{eq:renormalization_condition}.
In Eq.~\eqref{eq:Mc_EFT_latt}, $I_L$ is given by a sum over allowed momenta $ q = 2 \pi n/L$ where $n$ is an integer due to our use of periodic boundary conditions.
Moreover, the lattice spacing imposes a cutoff on the magnitude of the momentum, $\abs{ q} \leq \pi/a$.
These modifications lead to:
\begin{equation}
    I_L(E + i \epsilon, P) = \frac{i}{L} \sum_{q=-\pi/a}^{\pi/a} \frac{1}{E + i \epsilon - \frac{2}{a_t} \left[ 1 - \cos(aq) \right] - \frac{2}{a_t} \left[ 1 - \cos \left( a P - a q \right) \right] } \, ,
    \label{eq:latt_bubble}
\end{equation}
where the denominator contains the single-particle lattice dispersion relation,
\begin{equation}
    a_tE_1(q)=2\left[1-\cos(aq)\right]\, ,
    \label{eq:dispersion_relation}
\end{equation}
evaluated at $q$ and $P-q$.
By integrating in a Dirac delta function and invoking the Poisson summation formula, this sum can be brought into the form
\begin{equation}
    \label{eq:bubble_poisson}
    I_L(E + i \epsilon, P) = i \sum_{m \in \mathbb{Z}} \int_{-\pi/a}^{\pi/a} \frac{\dd{q}}{2 \pi} \frac{e^{imLk}}{E + i \epsilon - \frac{2}{a_t} \left[ 1 - \cos(aq) \right] - \frac{2}{a_t} \left[ 1 - \cos \left( a P - a q \right) \right]} \, .
\end{equation}
In this form, we immediately recognize the $m=0$ contribution as the infinite volume bubble integral.
By making a change of variable $a q \to  a \left( q + P/2 \right)$ one can perform the integral over $q$ analytically. After introducing $\phi = a P/2$, one obtains
\begin{equation}
    I_L(E + i \epsilon, P) = - \frac{i}{a} \left[ J_0(E + i \epsilon, P) + 2 \sum_{m=1} \cos(m N_x \phi) J_m(E + i \epsilon, P) \right] \, ,
\end{equation}
where $J_m$ is only the integral in Eq.~\eqref{eq:bubble_poisson} and can be written compactly as
\begin{align}
    J_m(E, P) & = \frac{r^{m N_x}}{\Delta} \, , \\
    \Delta & = \frac{4}{a_t} \sqrt{\left(1 - \frac{1}{4} a_t E \right)^2 - \cos^2 \phi} \\
    r & = \frac{\left(1 - \frac{1}{4} a_t E \right) - \sqrt{\left(1 - \frac{1}{4} a_t E \right)^2 - \cos^2 \phi}}{\cos \phi}
\end{align}

Finally, we are in a position to appropriately renormalize $V(a)$ and also obtain a discretized analog of $\cot \delta$ in Eq.~\eqref{eq:cot_delta_contact}.
First, our renormalization condition Eq.~\eqref{eq:renormalization_condition} is obtained by taking the $m = 0$ result above at $P = 0$ and $E = E_B^\star$,
\begin{equation}
    a V(a) = - 2 \sqrt{- \frac{E_B^\star}{m}} \sqrt{1 - \frac{1}{4} m E_B^\star a^2} \, .
\end{equation}
Taking the $a \to 0$ limit and making use of Eq.~\eqref{eq:physical_binding} reveals
\begin{equation}
    \label{eq:V_continuum}
    a V(a) \to - \abs{g} + O(a^2) \, ,
\end{equation}
which verifies our definition of $V(a)$ in the Hamiltonian.
Second, the discretized $\cot \delta$ is still given by $\lim_{L \to \infty} {\rm Re} \calM_L/{\rm Im} \calM_L$,
\begin{equation}
    \label{eq:lattice_cot_delta}
    \cot \delta(E, P) = - \frac{1}{V(a)} \frac{4}{a_t} \sqrt{\cos^2 \phi - \left( 1 - \frac{1}{4} a_t E \right)^2} \, .
\end{equation}
It is straightforward to check that the continuum limit of this relation indeed reduces to Eq.~\eqref{eq:cot_delta_contact} when using Eq.~\eqref{eq:V_continuum}.
Furthermore, this motivates our definition of $E^\star$ and $p^\star$ on the lattice,
\begin{align}
    a_t E^\star & = a_t E - 4 \left[ 1 - \cos \phi \right] \, , \label{eq:cm_separation_energy}\\
                & = 4 \cos \phi \left[ 1 - \cos (a p^\star) \right] \label{eq:cm_energy}\, .
\end{align}
In the calculations throughout this paper, we will take $a_t V(a) = -5.0$, which then corresponds to a lattice spacing of $a \approx 2.3 \, {\rm fm}$.
In turn, this gives our infinite volume benchmark value
\begin{equation}
    \label{eq:lattice_cot_delta_benchmark}
    \frac{\cot \delta}{\sin(a p^\star)} = - \frac{4}{a_t V(a)} = 0.8 \, .
\end{equation}
Note that this quantity is a purely real constant with respect to the CMF energy.

With the lattice model details established, we now investigate the finite-volume, lattice version of the deuteron two-point function and the phase shift determined from this correlator.
Here, we will use the lattice fields $c_{n, \sigma}$ in the correlation function; in other words, we define the lattice deuteron operator as $\calD(t, x_n) = c_{n, \downarrow}(t) c_{n, \uparrow}(t)$.
The finite-volume correlator in the discretized theory then follows again from the all-orders sum in Fig.~\ref{fig:bubble}$(b)$,
\begin{align}
    C_{L}(E,P;\epsilon,a) & = \frac{1}{a} \sum_{n=0}^{N_x - 1}  \int_0^\infty \dd{t} \, e^{i (E t - P  x_n)} C_L(t, x_n)        \\ 
                          & =  \frac{i I_L(E, P) }{1 + i a V(a)\, I_L(E, P)} \label{eq:latt_CL} \, ,
\end{align}
where
\begin{equation}\label{eq:real_space_correlator}
    C_L(t, x_n) = i \, \bra{0}\mathcal{D}(t, x_n)\mathcal{D}^\dagger(0,0)\ket{0} \, .
\end{equation}

\begin{figure}
    \centering
    \subfloat[]{\includegraphics[width=0.33\linewidth]{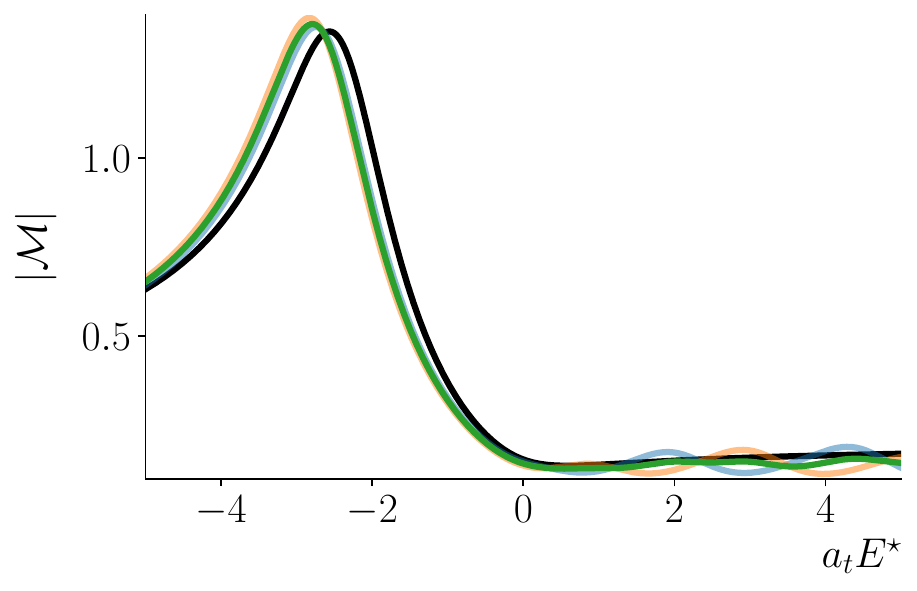}}
    \subfloat[]{\includegraphics[width=0.33\linewidth]{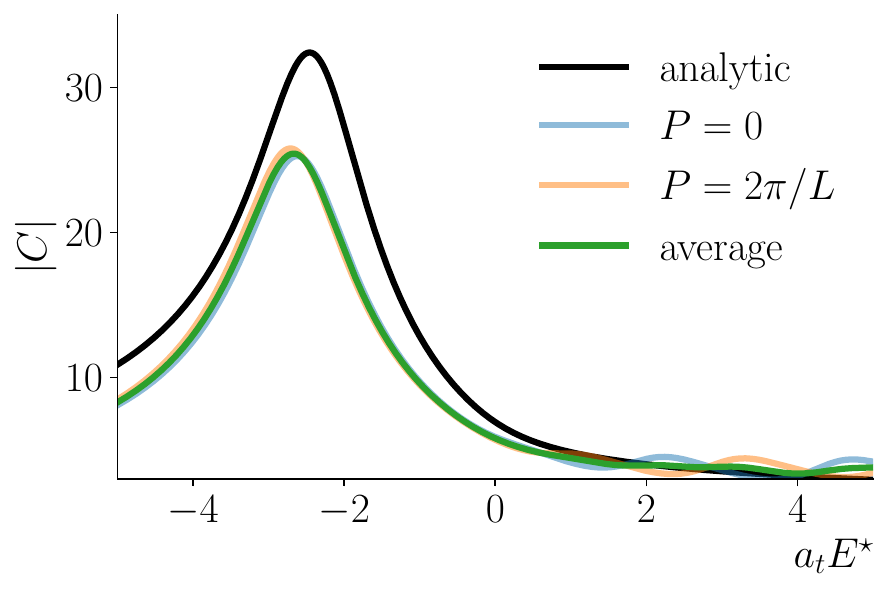}}
    \subfloat[]{\includegraphics[width=0.33\linewidth]{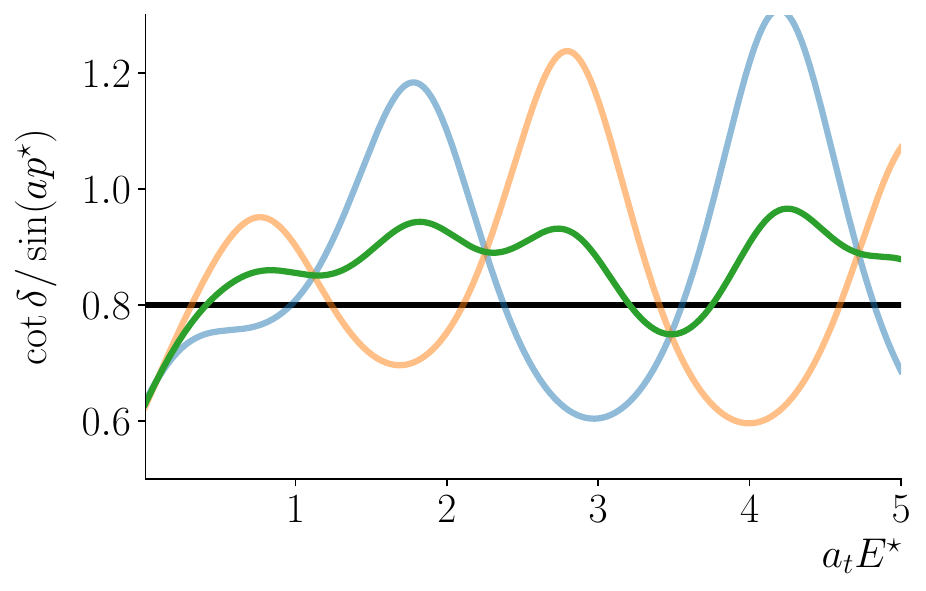}}
    \caption{Panel $(a)$ shows the magnitude of the amputated four-point function $\calM$, panel $(b)$ shows the magnitude of the deuteron two-point function, and panel $(c)$ shows the estimator for $\cot \delta/sin(a p^\star)$.
    In each panel, the infinite volume results are shown in black while the finite volume results for $N_x = 10$ and $P = 0$, $2 \pi/L$, and the boost average result are shown in blue, orange, and green, respectively. All results are shown for $a_t \epsilon = 0.75$.}
    \label{fig:amplitude_deuteron_cot}
\end{figure}

Recall the RESOs prescription involves averaging a finite-volume observable over similar kinematics at a finite value of $\epsilon$, i.e., shifting the energy to a complex value $E \mapsto E + i \epsilon$.
In Fig.~\ref{fig:amplitude_deuteron_cot} $(a)$ and $(b)$, we show the impact of this averaging for the amputated four-point function in Eq.~\eqref{eq:Mc_EFT_latt} and Eq.~\eqref{eq:latt_CL} compared to the corresponding infinite-volume, continuum versions in Eqs.~\eqref{eq:EFT_amp} and \eqref{eq:cont_corr}, respectively.
These functions are evaluated on a lattice with $N_x = 10$ and $a_t \epsilon = 0.75$.
In the limit $\epsilon \to 0$, both functions would consist of an infinite tower of poles above threshold, but the finite $\epsilon$ prescription smooths the poles out.
Moreover, the $P = 0$ (blue) and $P = 2 \pi/L$ (orange) curves individually oscillate about the infinite volume result (black) while their average is systematically closer to the infinite volume result over the range of energies considered.

In panel $(c)$ of Fig.~\ref{fig:amplitude_deuteron_cot} we show another natural choice of a finite volume estimator for Eq.~\eqref{eq:lattice_cot_delta_benchmark},
    \begin{align}
    \label{eq:phase_shift_estimator}
        \frac{\cot \delta(E^\star)}{\sin(a p^\star)} & = - \left \langle \frac{1}{\sin(a p^\star)} \frac{\operatorname{Im} C_L(E, P)}{\operatorname{Re} C_L(E, P)} \right \rangle_P \, .
    \end{align}
The infinite volume limit of this quantity is a real constant, making it a good benchmark for the RESOs prescription.
We show the real part of this quantity for $N_x = 10$ and $a_t \epsilon = 0.75$ as the regulator leads to a non-zero imaginary contribution.
One observes that the average of the $P = 0$ and $P = 2 \pi/L$ results clearly suppresses the finite-volume artifacts and is a better estimate of $\cot \delta/\sin(a p^\star)$ than either on its own.

\begin{figure}
    \centering
     \subfloat[]{\includegraphics[width=0.49\linewidth]{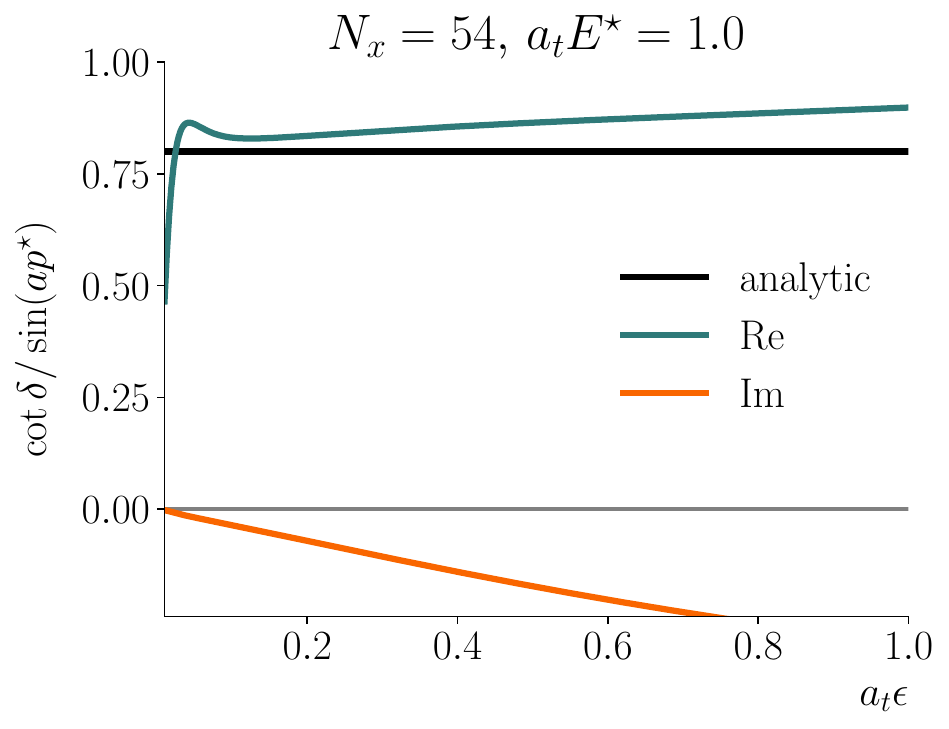}}
     \hfill
    \subfloat[]{\includegraphics[width=0.49\linewidth]{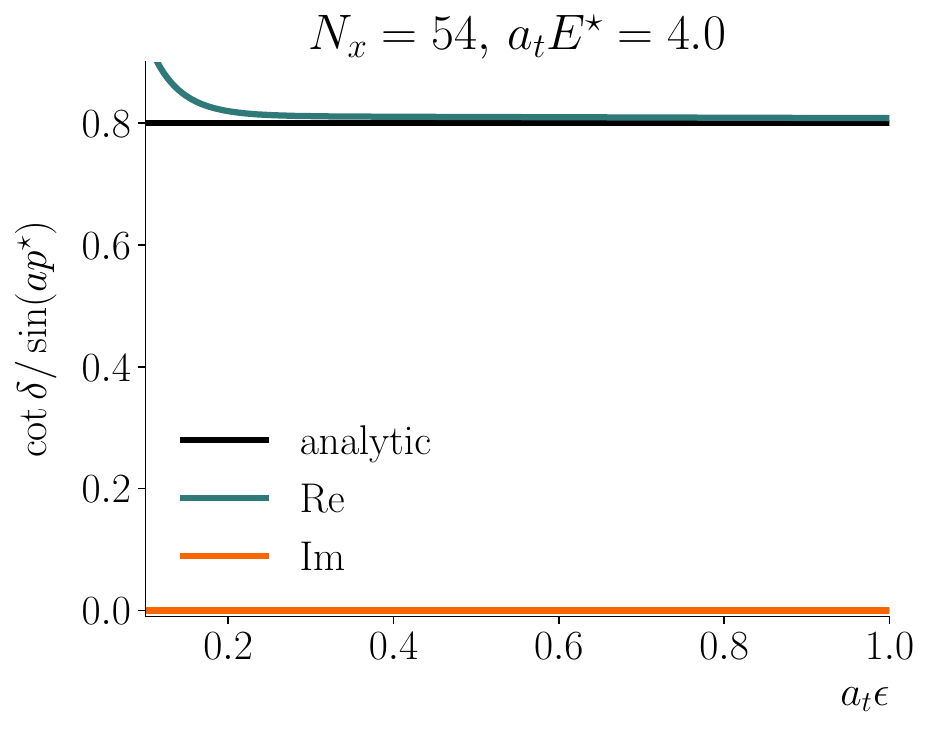}}
    \\
    \subfloat[]{\includegraphics[width=0.49\linewidth]{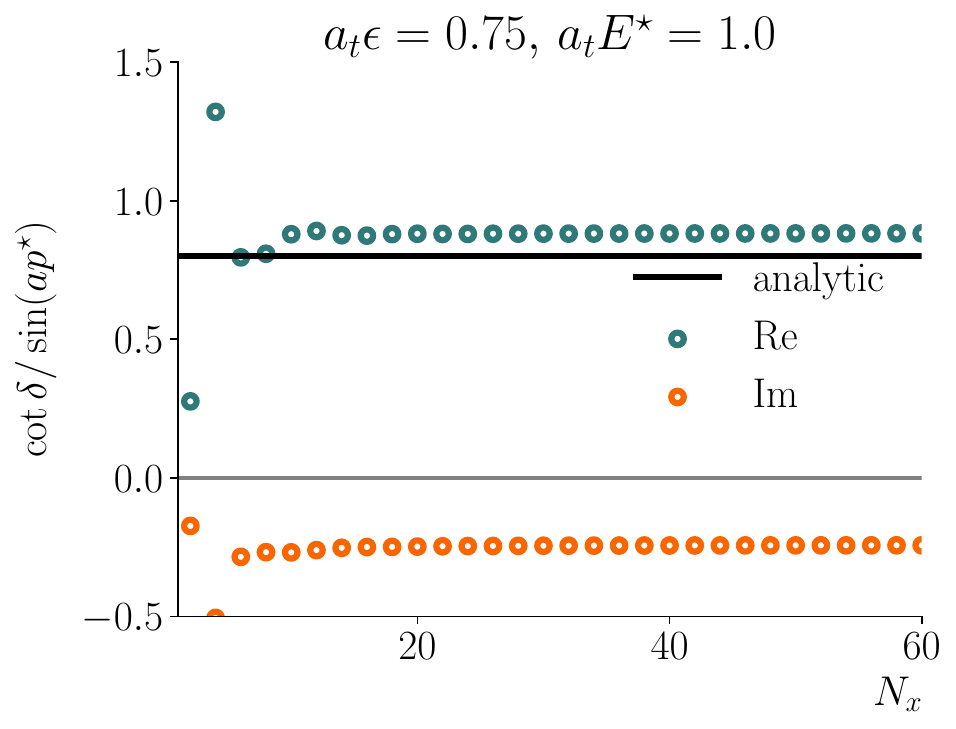}}
    \hfill
    \subfloat[]{\includegraphics[width=0.49\linewidth]{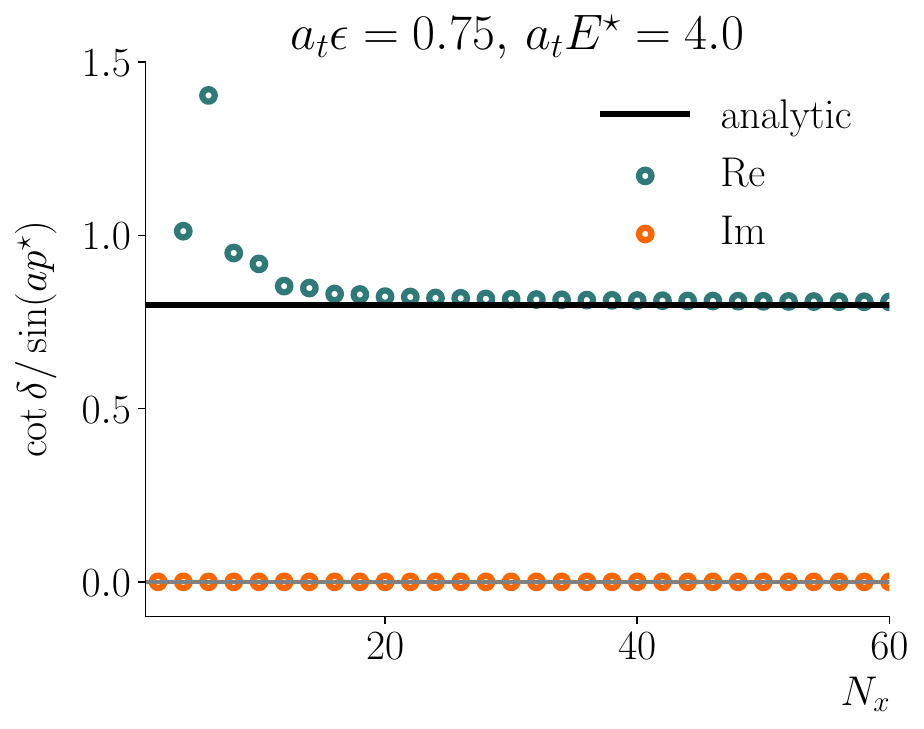}}
    \caption{Panels $(a)$ and $(b)$ show the $\epsilon$ dependence of $\cot \delta/\sin(a p^\star)$ for $N_x = 54$ at two different energies, $a_t E^\star = 1.0$ and  $a_t E^\star = 4.0$.
    Panels $(c)$ and $(d)$ show the volume dependence, i.e. $N_x$, for the same quantity and at the same energies.
    In all panels, the black lines correspond to the analytic prediction Eq.\eqref{eq:lattice_cot_delta_benchmark}, the blue (orange) points show the real (imaginary) part of the estimator Eq.~\eqref{eq:phase_shift_estimator}.}
    \label{fig:eps_L_dep}
\end{figure}

Next, we show both the $\epsilon$ and $N_x$ dependence of the estimator Eq.~\eqref{eq:phase_shift_estimator} in Fig.~\ref{fig:eps_L_dep}.
In panels $(a)$ and $(b)$ we show the $\epsilon$ dependence for $N_x = 54$, the largest lattice we will implement on the quantum hardware, and for $a_t E^\star = 1.0$ and $4.0$, respectively.
The blue (orange) lines show the real (imaginary) parts of the estimator.
At either energy, it is clear from the real part $\cot \delta/\sin(a p^\star)$ that $\epsilon$ cannot be made arbitrarily small.
On the other hand, increasing $\epsilon$ has a more significant impact on the imaginary part of the estimator at energies where $\epsilon/E^\star \sim 1$.
This can be understood through the Green's function $1/(E - H + i \epsilon)$.
If $\epsilon \ll E$, then one may expand in powers of $\epsilon/E$, which brings us closer to the situation we had in the infinite volume.
In panels $(c)$ and $(d)$, we show the $N_x$ dependence for the same characteristic choices of energy but for fixed $a_t \epsilon = 0.75$.
Again, at higher energies, the effect of $\epsilon$ on the imaginary part of the estimator is less pronounced.
At both energies, the finite-volume effects on the real part of the estimator saturate fairly quickly.

Finally, we note that the finite-volume effects on Galilean symmetry are milder than those on Lorentzian symmetry.
Indeed, while Lorentzian boosts are broken by the preferred frame chosen by periodic boundary conditions, Galilean boosts by lattice momenta are preserved.
Specifically, Galilean boosts by $P \mapsto P + 4 \pi/L$ are preserved up to lattice artifacts such that $P = 0$ and $P = 2 \pi/L$ are the only inequivalent frames.
However, there is also a reflection symmetry between $P = -2 \pi/L$ and $2 \pi/L$ that is broken by the ordering of Trotter layers in Sec.~\ref{sec:quantum_sim} (see Sec.~\ref{sec:trotter} for the Trotterized version of the theory).
In that case, we also average over $P = 0$ and $\pm 2 \pi/L$ to cancel this artifact.

\subsection{Infinite-volume correlators from unitarity and analyticity}
\label{sec:unitarity_corrs}

In this subsection, we provide a more general argument connecting the correlation functions of composite operators to the elastic scattering phase shift based on unitarity, following arguments similar to those presented in Ref.~\cite{Briceno:2020vgp}.    
Recall that the correlator of interest was given in Eq.~\eqref{eq:cont_corr},
\begin{equation}
    C_{\infty}(E^\star)
    = i \int d^{2}x\, e^{iE t - i P\cdot  x-\epsilon |t|}
    \langle 0|\mathbb T\{\calD_{\infty}(t,x)\calD_\infty^\dagger(0)\}|0\rangle\, ,
    \label{eq:app_Cmn_def}
\end{equation}
where $\mathbb T$ is the time-ordering operator. This means that we have kept the $t<0$ contribution, which in the non-relativistic theory considered here vanishes.

The correlator has two types of singularities in this window.  First, if the
channel supports a stable bound state, then below threshold, this correlation function would have a pole at $E^\star = E_B^\star$,
\begin{equation}
    C(E^\star) \supset
    \frac{|\langle 0|\calD_\infty(0)|B\rangle |^2}{E^\star-E_B^\star+i0} \, ,
    \label{eq:app_bound_state_pole}
\end{equation}
Second, there is the two-particle branch cut above the threshold for elastic scattering associated with the phase space, which in a non-relativistic $1+1D$ theory can be written as~\cite{Briceno:2020rar} 
\begin{align}
    \rho(E^\star) = \frac{m}{ 2 p^\star} \, .
\end{align}
The branch cut is due to the square root in the definition of $p^\star = \sqrt{m E^\star}$.
This cut manifests itself in the scattering amplitude, which is required by unitarity to satisfy 
\begin{equation}
    \Mc(E^\star)=\frac{1}{\rho\cot\delta(E^\star)-i\rho(E^\star)}\, ,
    \label{eq:M_ps}
\end{equation}
which is consistent with Eq.~\eqref{eq:EFT_amp} in the simple limit considered in our toy theory. 

This expression can be derived by isolating all singularities of the $s$-channel bubble diagrams appearing in Fig.~\ref{fig:bubble}($a$), and identifying the remainder as the principal value (PV) prescription of the loop. 
These PV contributions can be absorbed into an unknown function, typically called the K matrix, which is related to the scattering phase shift via
\begin{equation}
    \Kc(E^\star)^{-1}=\rho(E^\star)\cot\delta(E^\star)\, .
    \label{eq:app_K_phase_shift}
\end{equation}
A key point here is that for the toy theory considered here, the PV contributions exactly vanish. As a result, the scattering phase shift is completely constrained by the tree-level contribution, which explains why there is no energy dependence in Eq.~\eqref{eq:cot_delta_contact}.

Applying this set of steps to the correlation function, shown in Fig.~\ref{fig:bubble}($b$), we find
\begin{align}
    C(E^\star)
    &= i C^{\rm PV}(E^\star)
    + iA(E^\star)\,\rho(E^\star)
      \Big[1-i\Kc(E^\star)\rho(E^\star)\Big]^{-1}
      A(E^\star) \\
    &= iC^{\rm PV}(E^\star)
    + iA(E^\star)\,\rho(E^\star)\,
      \cos\delta(E^\star)\,e^{i\delta(E^\star)}
      A(E^\star)\, .
    \label{eq:app_C_phase_shift_form}
\end{align}
where $C^{\rm PV}$ is the correlator evaluated using the PV prescription, and $A(E^\star)$ is the sum over all diagrams coupling the deuteron operator to the two-particle scattering states using the PV prescription for the diagrams. The multiplicative factor of $i$ comes from the factor of $i$ present in Eq.~\eqref{eq:app_Cmn_def}.   Because $A(E^\star)$ depends on the interpolating operator used, in general, it is an unphysical amplitude. Both of these quantities are assured to be purely real. In the second equality, we have rewritten the correlation function in terms of the scattering phase shift. 

Using these expressions, it is easy to see that above threshold,
\begin{align}
    \operatorname{Im} C(E^\star)
    &= C^{\rm PV}(E^\star)
    + A(E^\star)\,\rho(E^\star)\,
      \cos^2\delta(E^\star)\,A(E^\star)\, ,
      \label{eq:app_Re_C}\\
    \operatorname{Re} C(E^\star)
    &= -A(E^\star)\,\rho(E^\star)\,
      \cos\delta(E^\star)\sin\delta(E^\star)\,
      A(E^\star)\, .
      \label{eq:app_Im_C}
\end{align}
It follows that the scattering phase shift can be reconstructed from the linear combination of terms,
\begin{equation}
    \cot\delta(E^\star)
    =-\frac{\operatorname{Im} C(E^\star)-C^{\rm PV}(E^\star)}{
    \operatorname{Re} C(E^\star)}\, .
    \label{eq:C_to_delta}
\end{equation}
As already mentioned, in the toy model considered here, the principal-value contributions of all loops are exactly equal to 0. Unlike the scattering amplitude and the unphysical production amplitudes, $A(E^\star)$ and $C^{\rm PV}$ exactly vanish if the PV contributions to loops vanish. This is because the first term in Fig.~\ref{fig:bubble}($b$) is a loop. As a result, in the case of interest
Eq.~\eqref{eq:C_to_delta} reduces to
\begin{align}
\cot\delta(E^\star)
    =-\frac{\operatorname{Im} C(E^\star)}{
    \operatorname{Re} C(E^\star)}\, .
    \label{eq:C_to_delta_v2}
    \end{align}
    
   This result not only justifies the analysis performed here, but it also shows that this trick does not hold in general, since $C^{\rm PV}\neq 0$ in general. Fortunately, using RESOs one can obtain these same amplitudes using four-point functions followed by LSZ. See Ref.~\cite{Carrillo:2024chu} for a detailed discussion on this procedure.

%% file: tensor_networks.tex
\section{Classical Simulations and Tensor Networks}
\label{sec:tensor}
Before turning to quantum hardware, we study the correlator using classical simulations. These calculations serve two purposes. First, they provide a noiseless reference for the hardware results. Second, they allow us to separate the Trotter, finite-time, and finite-volume contributions to the error of the estimator. Section~\ref{sec:exact_diag} describes exact diagonalization in the two-particle sector.
Sections~\ref{sec:qubit_encoding} and \ref{sec:trotter} give the qubit encoding and the Trotter decomposition. Section~\ref{sec:TN} describes the tensor-network implementation, and Sec.~\ref{sec:TN_benchmarks} presents the resulting benchmarks.

\subsection{Exact Diagonalization}
\label{sec:exact_diag}
This model conserves the number of nucleons of each given spin.
Therefore, the calculation of the time-ordered correlator in Eq.~\eqref{eq:real_space_correlator} can be done efficiently by restricting to the subsector of the Hilbert space that only contains exactly one particle of each spin.
This Hilbert space is spanned by states of the form
\begin{equation}
    \ket{n,m} = c_{n,\uparrow}^\dagger c_{m,\downarrow}^\dagger \ket{0},
\end{equation}
and thus has dimension $N_x^2$.
This is to be contrasted with the dimension $4^{N_x}$ of the full Hilbert space of the theory, which is exponential in the volume.
The correlator in Eq.~\eqref{eq:real_space_correlator} reduces to a matrix element
\begin{equation}
    C_L(t,x) = i\bra{x,x} e^{-itH} \ket{0,0}
\end{equation}
within this subspace.
For the volumes that will be considered in this paper, this can be directly tackled using traditional matrix methods.

In contrast to our present situation, interacting relativistic theories do not generically preserve particle number.
Thus, in preparation for future studies, it is important to consider alternate classical simulation methods that can be used for benchmarking purposes.
Fortunately, for one-dimensional theories, tensor networks offer such an alternative.
It is likely that in the near future, applications of RESOs will access the realm of relativistic theories, while still confined to one-dimensional models.
We will therefore explain in detail how to perform the calculation of Eq.~\eqref{eq:real_space_correlator} using matrix product states (MPS).

\subsection{Encoding onto Qubits}
\label{sec:qubit_encoding}
For implementations on both tensor networks and digital quantum processors, it is necessary to map the fermion degrees of freedom in the theory onto qubits. 
In this work, the fermion encoding is performed using a Jordan-Wigner transformation.
For this, we first encode the degrees of freedom on a point-split lattice with $2N_x$ sites.
On it, we define a fermionic field $\eta$ related to our original fermions by
\begin{equation}
    \eta_{2n} = c_{n,\uparrow}
    \quad\text{and}\quad
    \eta_{2n + 1} = c_{n,\downarrow}.
\end{equation}
We will use $i=0,\dots,2N_x - 1$ to label the sites of this new lattice.
Having defined $\eta_i$, we can then map it onto qubits using the standard Jordan-Wigner transform
\begin{equation}
    \eta_j = \frac{X_j+i Y_j}{2} \prod_{j' < j} Z_{j'} \  ,
    \label{eq:JW_trans}
\end{equation}
where $j,j'<2N_x$ are integers enumerating the sites and $X_j$, $Y_j$, $Z_j$ are Pauli operators at site $j$. 

In order to express the qubit form of the Hamiltonian, we first write it in the point-split lattice
\begin{equation}
    a_tH = \sum_i 2\eta_i^\dagger\eta_i - \eta_{i + 2}^\dagger\eta_i - \eta_i^\dagger \eta_{i+2} + a_tV\sum_n \eta_{2n}^\dagger\eta_{2n}\eta^\dag_{2n+1}\eta_{2n+1}.
\end{equation}
Using Eq.~\eqref{eq:JW_trans}, we can express the number operators in this Hamiltonian in terms of $Z_i$ operators.
For most $i\leftrightarrow i+2$ hopping terms, the only surviving piece of the Jordan-Wigner string is the one at the middle site $i+1$, yielding the local term
\begin{equation}
    \begin{aligned}
        \eta_{i+2}^\dagger\eta_i + \eta_i^\dagger\eta_{i+2} 
&= \frac{1}{4}(X_{i+2} -iY_{i+2})Z_{i+1}Z_i(X_i + i Y_i) + \text{h.c.}\\
&= \frac{1}{4}(X_{i+2} -iY_{i+2})Z_{i+1}(X_i + i Y_i) + \text{h.c.}\\
&= \frac{1}{2}X_{i+2}Z_{i+1}X_i + \frac{1}{2}Y_{i+2}Z_{i+1}Y_i. 
    \end{aligned}
\end{equation}
This leaves us with the Hamiltonian
\begin{equation}\label{eq:HamPauli}
    a_tH = -\frac{1}{2}\sum_i X_{i+2}Z_{i+1}X_i + Y_{i+2}Z_{i+1}Y_i + \frac{a_tV}{4}\sum_n Z_{2n}Z_{2n+1} - \left(1 + \frac{a_tV}{4}\right)\sum_i Z_i.
\end{equation}

It is important to remark, however, that this result is only valid for open chains.
The argument above fails if hopping terms $i=0\leftrightarrow i=2N_x-2$ and $i=1\leftrightarrow i=2N_x -1$, which wind around the lattice, are present.
For example, for the first we have
\begin{equation}
    \eta_{0}^\dagger\eta_{2N_x -2} + \eta_{2N_x-2}^\dagger\eta_0 = \frac{1}{4}(X_0 - iY_0)Z_{2N_x -3}\cdots Z_0(X_{2N_x -2} + iY_{2N_x - 2}) + \text{h.c.}.
\end{equation}
Supplying the remaining two terms required to form a fully winding Jordan-Wigner string
\begin{equation}
    Z_{2N_x-1}\cdots Z_0 = (-1)^N,\quad N:=\sum_i \eta_i^\dagger\eta_i,
\end{equation}
we conclude that
\begin{equation}
    \begin{aligned}
        \eta_{0}^\dagger\eta_{2N_x -2} + \eta_{2N_x-2}^\dagger\eta_0 &= -\frac{1}{4}(X_0 - iY_0)Z_{2N_x - 1}Z_{2N_x - 2}(X_{2N_x -2} + iY_{2N_x - 2})(-1)^N + \text{h.c.}\\
                                                                     &=-\left(\frac{1}{2}X_{0}Z_{2N_x - 1}X_{2N_x - 2} + \frac{1}{2}Y_{0}Z_{2N_x - 1}Y_{2N_x - 2}\right)(-1)^N.
    \end{aligned}
\end{equation}
A similar result is available for the other winding hopping term.
We therefore conclude that the Hamiltonian in Eq.~\eqref{eq:HamPauli} can still be used as long as one remembers to use (anti-)periodic boundary conditions in sectors with an (even) odd number of particles.
For the calculations in this paper we will always be in the two-particle sector, requiring anti-periodic boundary conditions.

\subsection{Trotterized Time Evolution}
\label{sec:trotter}
Implementing time evolution on a quantum computer requires decomposing  $e^{-i H t}$ into the native gates.
In practice, the time-evolution operator is often replaced by a Trotterized version, where the Hamiltonian is decomposed into individual pieces $H=\sum_j H_j$, such that each $e^{-i H_j t}$ is easily compilable, and the time-evolution operator is approximated by
\begin{equation}
    e^{-i H \Delta t} = \prod_j e^{-i H_j \Delta t}+ \mathcal{O}(\Delta t^2) \, .
\end{equation}
Since the aim of our tensor networks is to benchmark quantum computations, we will implement time evolution in them through the same decomposition.
In this setting, it is known as time-evolving block decimation~\cite{Vidal:2003lvx}.

For this work, we will use the Trotter decomposition\footnote{If one uses a lattice with $N_x$ odd, then the individual products over hopping terms contain terms that act on the same sites and cannot be implemented in parallel. This complication is not present on lattices with an even number of sites.}
\begin{align}
    U(\Delta t) =& \left(\prod_{n} e^{-i \frac{a_tV}{4} \frac{\Delta t}{a_t} Z_{2n} Z_{2n+1}}\prod_i e^{i \left(1 + \frac{a_tV}{4}\right)\frac{\Delta t}{a_t} Z_i}\right) \nonumber \\
                 &\times \left(\prod_{i=3 \mod 4} e^{-i\Delta t h_i}\right) \left(\prod_{i=2\mod 4} e^{-i\Delta t h_{i}}\right) \nonumber \\
                 &\times\left(\prod_{i=1\mod 4} e^{-i\Delta t h_{i}}\right)\left(\prod_{i=0\mod 4} e^{-i\Delta t h_{i}}\right) \ \ \ ,
                 \label{eq:TrotterDecomp}
\end{align}
where $h_i$ is the term in the Hamiltonian
\begin{equation}
    a_th_i = -\frac{1}{2} \left(X_i Z_{i+1} X_{i+2} + Y_i Z_{i+1} Y_{i+2}\right) \ \ \ ,
\end{equation}
implementing the $i\leftrightarrow i+2$ hopping.

\subsection{Tensor Networks}
\label{sec:TN}
\begin{figure}
    \centering
    \includegraphics[width=0.7\linewidth]{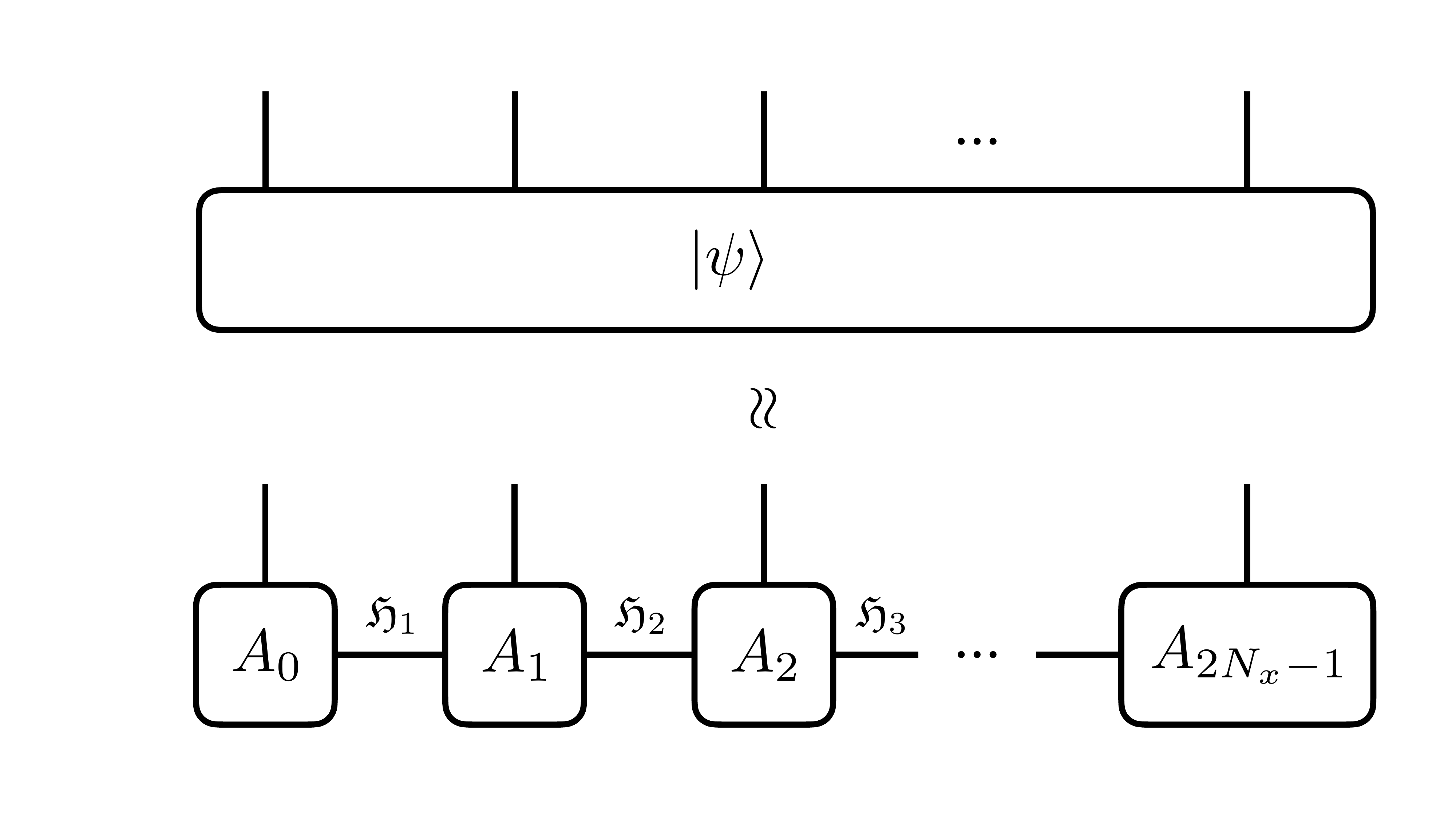}
    \caption{Contraction used to reconstruct states from tensors in an MPS.}
    \label{fig:mps_contraction}
\end{figure}

Using MPS representations, states $\ket{\psi}\in \qty(\mathbb{C}^2)^{\otimes 2N_x}$ can be efficiently approximated and stored in terms of tensors $A_i \in \mathfrak{H}_{i-1}^*\otimes \mathbb{C}^2\otimes \mathfrak{H}_i$, for $i=0,\dots,2N_x-1$ and with $\mathfrak{H}_{-1} = \mathfrak{H}_{2N_x} = \mathbb{C}$.
The state of interest can be obtained from these tensors through the contraction depicted in Fig.~\ref{fig:mps_contraction}.
While the original Hilbert space has dimension $2^{2N_x}$, the space of these tensors has dimension $\sim 2N_x\chi^2$, in terms of the maximum bond dimension $\chi := \max_i\dim\mathfrak{H}_i$.
For low-energy states of gapped local one-dimensional systems, it is known that the bond dimension asymptotes to a constant as $N_x$ grows~\cite{Hastings:2007iok,Arad:2017msj}, leading to efficient storage of the system in classical memory.
Real-time evolution generically violates this area law.
However, for local quenches, such as the ones required for RESOs, it is expected that entanglement entropy will grow logarithmically in time \cite{Calabrese:2007mtj,Nozaki:2014hna,Asplund:2014coa}.
This is of course simplified in our present situation since our system will remain within the two-particle subspace.

Similarly, the individual terms in the Trotter decomposition of Eq.~\eqref{eq:TrotterDecomp} can be implemented as local tensors.
For example, the hopping $i\leftrightarrow i+2$ term is a map $(\mathbb{C}^2)^{\otimes 3} \rightarrow (\mathbb{C}^2)^{\otimes 3}$.
This is, however, equivalent to a tensor in $(\mathbb{C}^2)^{\otimes 3}\otimes \left((\mathbb{C}^2)^*\right)^{\otimes 3}$, with three incoming physical legs and three outgoing physical legs.
Being able to implement time evolution, we can now store the individual time steps
\begin{equation}
    \ket{\psi(t)}:= U(\Delta t)^{t/\Delta t}\calD^\dagger(0,0)\ket{0}_L,\quad t=0,\Delta t,\dots, N_t\Delta t.
\end{equation}
As we will now show, the correlator in Eq.~\eqref{eq:real_space_correlator} can be fully reconstructed from this single trajectory.

The first ingredient we will need for this is to note that $\ket{\psi(-t)}$ can be obtained simply from $\ket{\psi(t)}$.
For this we remark that the $Z$ basis introduces an anti-unitary operator $C$ on $\qty(\mathbb{C}^2)^{\otimes 2N_x}$, with $C^2 = 1$, given by complex conjugation of components.
The operator $C$ is also referred to as a real structure.
In this real structure, $\ket{0}$, $H$ and $\calD^\dag(0,0)$ are real,
\begin{equation}
    C\ket{0} = \ket{0},\quad CHC = H\quad\text{and}\quad C\calD^\dag(0,0)C = \calD^\dag(0,0),
\end{equation}
on account of their components being real in the computational basis.
In particular, we have $Ce^{-iHt}C = e^{iHt}$, so that
\begin{equation}
    C\ket{\psi(t)} = \ket{\psi(-t)}.
\end{equation}
Fortunately, since the physical legs of the tensors $A_i$ are stored in the computational basis, $C$ can be efficiently implemented by complex conjugating all the components of these tensors.

\begin{figure}
    \centering
    \includegraphics[width=0.65\linewidth]{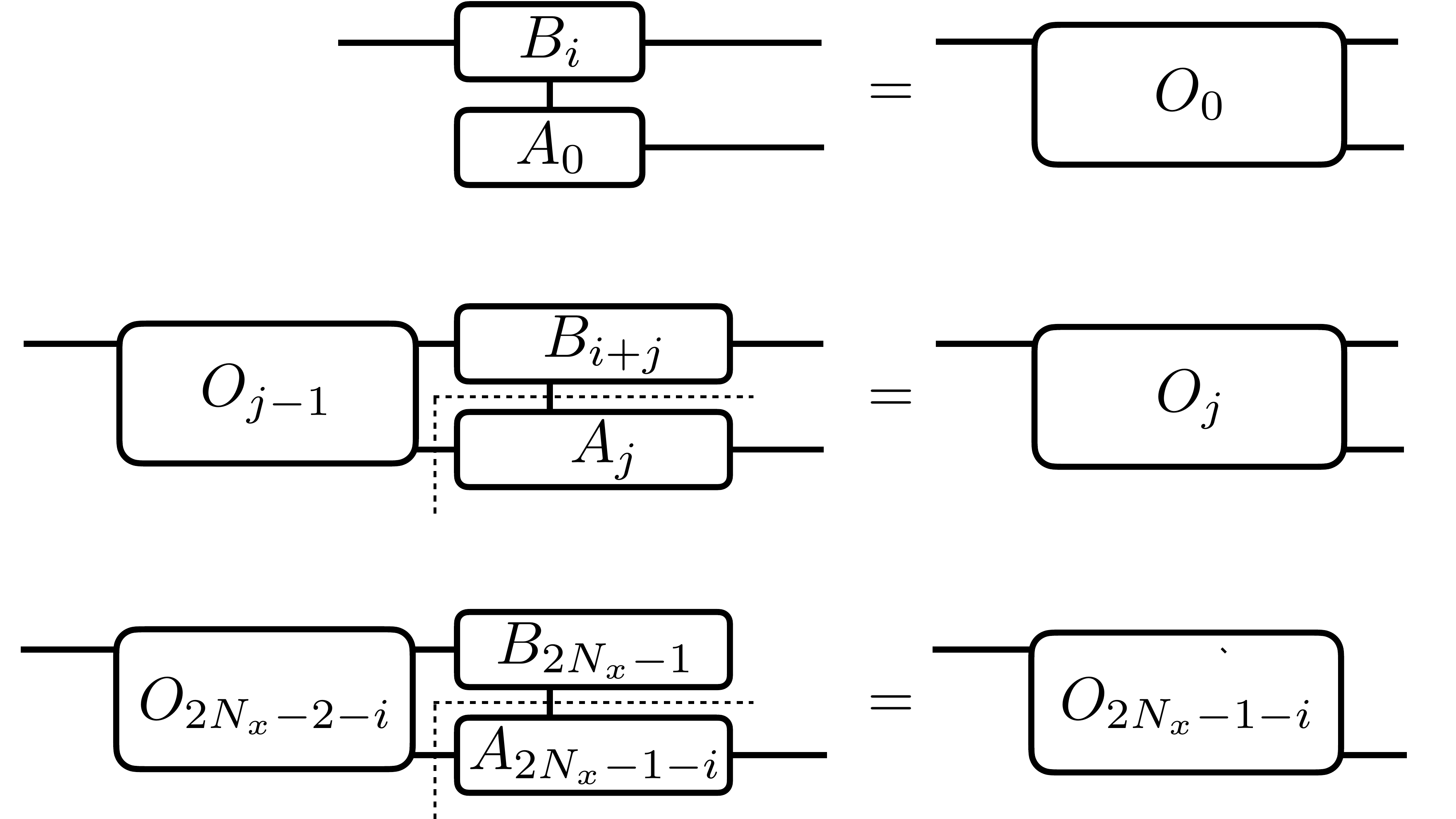}
    \caption{The contractions necessary to build the tensor $O_{2N_{ x} - 1 - i}$.
        Dashed lines are used to separate intermediate tensors when multiple contractions are necessary. 
    }
    \label{fig:translated_contraction}
\end{figure}

\begin{figure}
    \centering
    \includegraphics[width=0.9\linewidth]{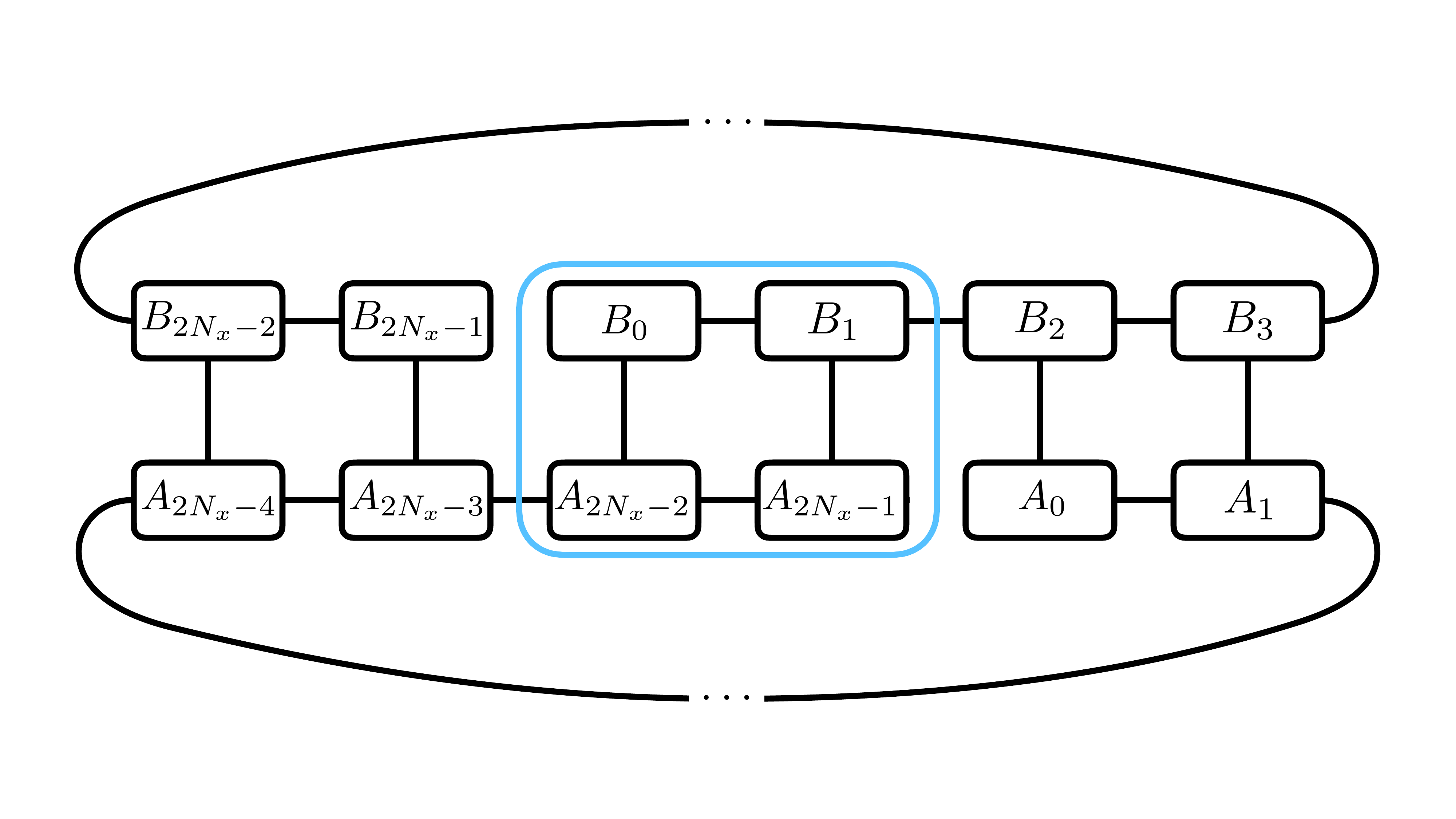}
    \caption{Full contraction in the inner product $\mel{\psi}{T^2}{\phi}$.
        The contraction inside the blue square corresponds to $O_{2N_x - 1}$, while the outer one is $O_{2N_x - 3}$.
    }
    \label{fig:full_translated_contraction}
\end{figure}

The second ingredient will be an efficient implementation of matrix elements of the form $\mel{\psi}{T^i}{\phi}$.
Here, $T$ is the translation operator by a site in our point-split lattice, for which 
\begin{equation}
    T\ket{s_0,\dots,s_{2N_x -1 }} = \ket{s_{2N_x-1},s_0,\dots,s_{2N_x -2}}.    
\end{equation}
To implement this, let $A_i$ and $B_i$ be the tensors used in the MPS representation of $\ket{\phi}$ and $\bra{\psi}$, respectively.
We can first form the contraction $O_0 = B_iA_0$.
For $j=1,\dots,2N_{ x} - 1 - i$ we can then build the tensor $O_j$ recursively as $O_j = (O_{j-1}B_{i+j})A_j$, with the order of operations chosen so that no intermediate tensors have dimension $\order{\chi^4}$.
This leaves us ultimately with a tensor $O_{2N_{x} - 1 - i}$ with two external virtual (horizontal) legs, and this construction is shown graphically in Fig.~\ref{fig:translated_contraction}.
Note that the dimensionality of the tensors involved can be estimated as $\order{\chi^n}$, with $n$ the number of virtual legs.
Simultaneously, we can construct the tensor $O_{2N_{x} - i} = B_0A_{2N_{x} - i}$.
This is grown iteratively as $O_j = (O_{j-1}B_{j - 2N_{x} + i})A_j$ for $j=2N_{x} - i + 1,\dots, 2N_{x} - 1$. 
This leaves us with another tensor $O_{2N_{x} - 1}$ with two external virtual legs.
Finally, $\mel{\psi}{T^i}{\phi} = O_{2N_{x} - 1 - i}O_{2N_{x}-1}$.
The full contraction used in the construction of this inner product is shown in Fig.~\ref{fig:full_translated_contraction}.
Unlike traditional tensor network contractions, which only involve intermediate tensors of $\order{\chi^2}$, this algorithm requires intermediate tensors of $\order{\chi^3}$.

A subtle point in this discussion is that $T$ is not a symmetry of our Hamiltonian; $T$ maps the on-site pairs $(2n, 2n+1)$ onto $(2n+1, 2n+2)$.
Moreover, the use of anti-periodic boundary conditions implies that $T^2$ is also not a symmetry of our Hamiltonian.
Instead, the physical symmetry is the translation $\mathcal{T}^2$ of our fermions by two sites in the point-split lattice.
As explained in~\cite{Seiberg:2023cdc}, the relationship between $\mathcal{T}$ and $T$ is non-local since the qubit operators are non-local from our physical fermionic point of view.

To implement $\mathcal{T}$ on our qubit degrees of freedom, we recall that the $Z_i$ operators are locally related to the particle density operators at that site.
We can therefore set
\begin{equation}
    \mathcal{T}Z_i\mathcal{T}^{-1} = Z_{i+1}.
\end{equation}
Consequently, a translation of a Jordan-Wigner string starting at $i=0$, now starts at $i=1$.
Since our fermion operators $\eta_i$ are related to the qubit operators via strings starting at $i=0$, the translation operator must supplement the remaining piece of the string.
We conclude that for $i=0,\dots,2N_x-2$ we have
\begin{equation}
    \mathcal{T}X_i\mathcal{T}^{-1} = X_{i+1}Z_0,
\end{equation}
with an analogous equation for the $Y_i$ operator.
On the other hand, remembering that $\eta_0$ has no string attached to it, for $i=2N_x-1$ we must have
\begin{equation}
    \mathcal{T}X_{2N_x-1}\mathcal{T}^{-1} = X_0Z_0(-1)^N,
\end{equation}
with the same result for $Y_{2N_x-1}$.

The response of the operators $Z_i$ to translations guarantees that in their associated basis, translation acts as one would expect, up to a phase
\begin{equation}
    \mathcal{T}\ket{s_0,\dots,s_{2N_x -1 }} = f(s_0,\dots,s_{2N_x-1})\ket{s_{2N_x-1},s_0,\dots,s_{2N_x -2}}.
\end{equation}
The response of the $X_i$ operators, on the other hand, constrains that phase.
For $i=0,\dots,2N_x-2$, we have
\begin{equation}
    \mathcal{T}X_i\ket{s_0,\dots,s_{2N_x-1}} = (-1)^{s_{2N_x-1}}X_{i+1}\mathcal{T}\ket{s_0,\dots,s_{2N_x-1}}.
\end{equation}
This implies that the phases must satisfy
\begin{equation}
    f(s_0,\dots,s_i+1,\dots,s_{2N_x-1}) = (-1)^{s_{2N_x-1}}f(s_0,\dots,s_{2N_x-1}).
\end{equation}
On the other hand, for $i=2N_x-1$, we have
\begin{equation}
    \mathcal{T}X_{2N_x-1}\ket{s_0,\dots,s_{2N_x-1}} = (-1)^{s_0+\cdots + s_{2N_x-2}}X_{0}\mathcal{T}\ket{s_0,\dots,s_{2N_x-1}}.
\end{equation}
This implies that 
\begin{equation}
    f(s_0,\dots,s_{2N_x-1}+1) = (-1)^{s_0+\cdots+s_{2N_x-2}}f(s_0,\dots,s_{2N_x-1}).
\end{equation}

Using these relations we can relate all phases to that of $f(0,\cdots,0)$.
We choose this to be one, so that
\begin{equation}
    f(s_0,\dots,s_{2N_x-1}) = (-1)^{s_{2N_x-1}(s_0+\cdots +s_{2N_x-2})} = 
    \begin{cases}
        1, & \text{$N$ is odd}\\
        (-1)^{s_{2N_x-1}}, & \text{$N$ is even}.\\
    \end{cases}
\end{equation}
We will only need to apply translations to states with an even number of particles, on which
\begin{equation}
    \mathcal{T} = TZ_{2N_x-1} = Z_0T.
\end{equation}
This generalizes to larger translations
\begin{equation}
    \mathcal{T}^i = Z_0\cdots Z_{i-1}T^i,
\end{equation}
so that we conclude that, on states with an even number of particles, fermion translation corresponds to qubit translation with an appended Jordan-Wigner string.

Assembling these ingredients, we find
\begin{equation}\label{eq:tn_correlator}
    C_L(t,x_n) = i \mel{\psi(-t_1)}{\mathcal{T}^{-2n}}{\psi(t_2)} = i  \mel{\psi(-t_1)}{Z_0\cdots Z_{2N_x-2n-1}T^{-2n}}{\psi(t_2)},
\end{equation}
where $t_1$ and $t_2$ are any pair of times for which $t = t_1 + t_2$.
This yields multiple estimators for the same quantity, which can be used to improve its precision, as we discuss in the next section.

\subsection{Benchmarks}
\label{sec:TN_benchmarks}
\begin{figure}
    \begin{center}
        \includegraphics[width=0.9\textwidth]{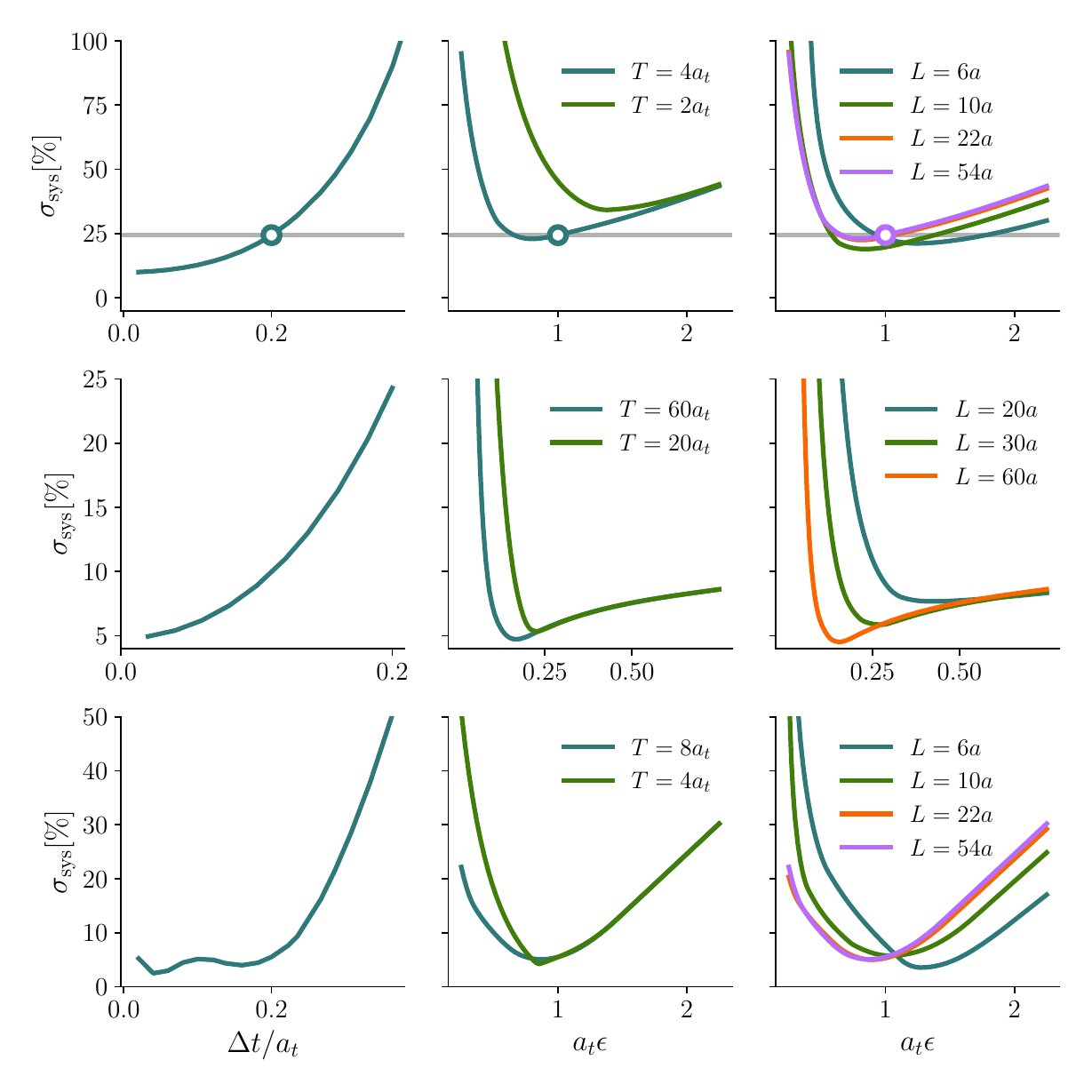}
    \end{center}
    \caption{Average relative error, $\sigma_{\rm sys}$, of the estimator in Eq.~\eqref{eq:phase_shift_estimator} with respect to the analytic value in Eq.~\eqref{eq:lattice_cot_delta_benchmark}, over $a_tE^\star\in[0,2]$, as a function of $\Delta t$, $\epsilon$, $T$, and $N_x$. Unless indicated, the parameters in each row are held at their nominal values. First row: $\Delta t=0.2a_t$, $a_t\epsilon=1$, $T=4a_t$, $N_x=54$, as on hardware; circles mark the hardware parameters. Second row: $\Delta t=0.02a_t$, $a_t\epsilon=0.2$, $T=60a_t$, $N_x=54$. Third row: same trajectory as
the first row, using Eq.~\eqref{eq:tn_correlator} to reach $T=8a_t$. More details are presented in the body.}\label{fig:benchmark}
\end{figure}

We will now use the tensor network methodologies to benchmark current and potential future quantum calculations of the estimator in Eq.~\eqref{eq:phase_shift_estimator} for the phase shift.
In Fig.~\ref{fig:benchmark} we show the average relative error $\sigma_{\text{sys}}$ between this estimator and the nominal value $0.8$ in the energy range $a_tE^\star \in [0,2]$.
We study the dependence of this error on $\Delta t$, $\epsilon$, $T$ and $L$.
Within each row in the figure, a set of nominal parameters has been chosen which, unless indicated otherwise in the figure, is held fixed.

The nominal parameters for the first row coincide with those used in the largest calculation we performed on quantum hardware, presented in Sec.~\ref{sec:quantum_sim}.
These are $\Delta t = 0.2a_t$, $a_t\epsilon = 1$, $T=4a_t$, $L = 54a$.
We extract the required correlators from the trajectory $\ket{\psi(t)}$ up to $t=T$.
In Eq.~\eqref{eq:tn_correlator} we always chose $t_1=0$ and $t_2=t$.
In circles, we have indicated the prediction from our tensor networks of the error in the quantum hardware calculation, taking into account all potential sources of uncertainty other than the noise inherent in the quantum device.
From this benchmark, we expect the quantum hardware determination to have an error of approximately $24\%$.
The results from different volumes all have errors comparable to one another.
This is because, as is shown in Fig.~\ref{fig:L54Correlator}, for the limited time evolution we have access to on current hardware, the correlators cannot explore large volumes.
Accordingly, the finite-time effects dominate finite-volume effects.
Indeed, our results show that if we had done calculations with half the time evolution, the error would have increased to close to $40\%$, even for an optimal choice of $\epsilon$.

\begin{figure}
    \centering
    \includegraphics[width=0.9\linewidth]{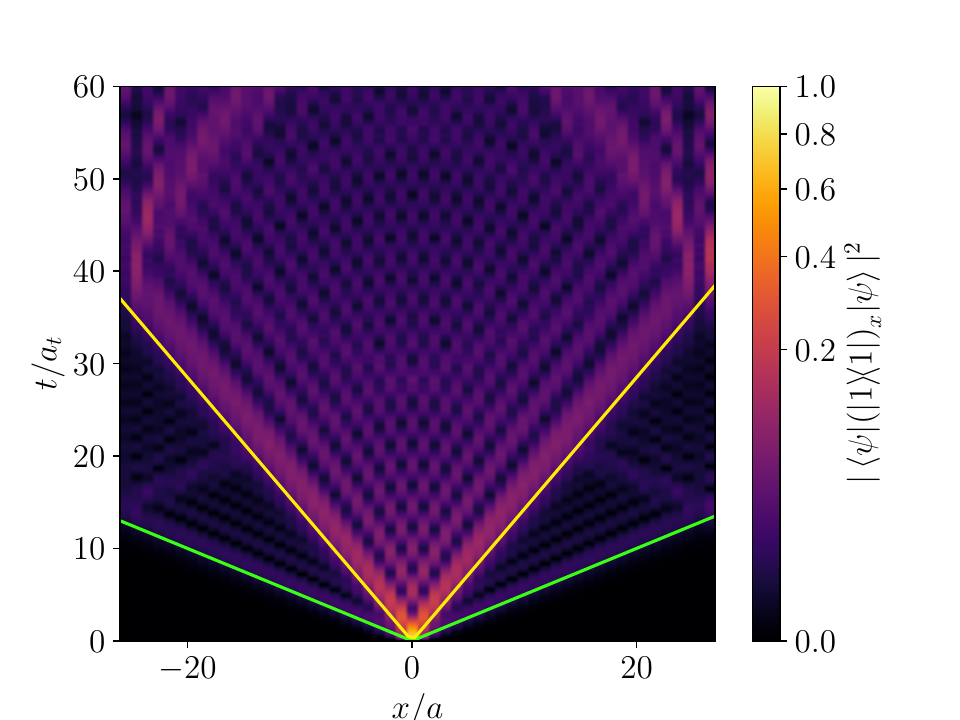}
    \caption{Time evolution of the expectation value of the operator $(\op{1})_x$.
        The green line corresponds to an expansion with velocity $(ma)^{-1}$, while the yellow one corresponds to one with velocity $v_\text{max}^D$.
    }
    \label{fig:particle_density}
\end{figure}

For the second row, we have chosen parameters outside the scope of current hardware.
We have kept the volume at $L=54a$, but increased the time extent achieved by an order of magnitude to $T=60a_t$.
As a result, the trajectory $\ket{\psi(t)}$ is now able to explore the whole volume available, as shown in Fig.~\ref{fig:particle_density}.
The longer time extent allows for Trotter errors to compound, so we have also reduced the Trotter step by an order of magnitude to $\Delta t = 0.02a_t$.
With these parameters, we can obtain determinations of the scattering amplitude with smaller $\epsilon$, that is, closer to the real energy axis.
Accordingly, we can obtain errors closer to $5\%$.
Moreover, we are now in a regime where finite-volume errors dominate over finite-time ones, and we can see improvement in our results with larger lattices.

The third row reuses the same trajectory $\ket{\psi(t)}$ of the first row but takes full advantage of Eq.~\eqref{eq:tn_correlator}.
In particular, our tensor network methodology allows us to double the time extent to $T=8a_t$ without computing any further time evolution.
Moreover, for any given $t$, there are various choices of $t_1$ and $t_2$ for which $t_1+t_2=t$.
While for a real Hamiltonian we have shown that all these choices are equivalent, the effective Hamiltonian simulated through our Trotter decomposition is not purely real.
Accordingly, different choices of $t_1$ and $t_2$ lead to different finite-$\Delta t$ effects.
By averaging over them, we see an effective reduction of these effects.
For example, with the same Trotter step of $0.2a_t$ used on the quantum hardware, we see that the errors are now comparable to the ones obtained through the more expensive trajectory utilized in the second row.

We finalize this section by commenting on the lessons learned from the trajectory in Fig.~\ref{fig:particle_density}.
This figure is most easily interpreted by noting that the operator $\op{1}_x$ measures whether a particle is present at $x$,
so that the plot corresponds to the probability of finding a particle.
For a single nucleon, this would be interpreted as the square of the wave function of the particle.
Due to its maximal localization, this wave function would be an even superposition of all allowed momenta.
Each mode then has a velocity $v = \dv{E}{p}$, which in light of the dispersion relation in Eq.~\eqref{eq:dispersion_relation} is bounded by $(ma)^{-1}$.
In contrast, the time evolution of the interpolating operator for the deuteron is more involved.
Since this is in the two-particle sector, its interpretation is more complicated.
However, one can identify two envelopes.
The subdominant one behaves similarly to the one associated with the free nucleons.
The dominant one is instead bounded by a speed $v_\text{max}^D = (e^{a\kappa}ma)^{-1}$, where $a\kappa = \sinh^{-1}(-a_tV/4)$ is the binding momentum at zero deuteron momentum.
This corresponds to the maximum speed of a deuteron obtained through the dispersion relations in Eqs.~\eqref{eq:cm_separation_energy} and~\eqref{eq:cm_energy} with $p^*=i\kappa$.
These two domains can be associated with free and bound components of the wave function in this two-particle sector.

%% file: quantum_hardware.tex
\section{Quantum Hardware Calculation}
\label{sec:quantum}
Having defined the target observables in Sec.~\ref{sec:analytic_results} and benchmarked the expected systematic errors with classical simulations in Sec.~\ref{sec:tensor}, we now turn to the quantum computation of the regulated correlator.
Section~\ref{sec:trotter_gates} gives the Trotterized time-evolution circuit. 
Section~\ref{sec:corr_comp} describes the measurement of time-ordered correlators using Majorana-string insertions and Hadamard-test circuits. 
Section~\ref{sec:error} summarizes the error-mitigation strategy, and Sec.~\ref{sec:quantum_sim} presents the analysis of the correlators and the main results of the scattering observables, which were previously presented in Ref.~\cite{Briceno:2026hbx}.

\subsection{Gates for Trotterized Time Evolution}
\label{sec:trotter_gates}

\begin{figure}
    \centering
    \begin{quantikz}
        &\ctrl{1} &\qw                  & \ctrl{1}&\qw \\
        &\targ{}  & \gate{e^{i\theta Z}}& \targ{} &\qw
    \end{quantikz}
    \caption{Quantum circuit to implement $e^{i\theta Z_1 Z_2}$}
    \label{fig:ZZCircuit}
\end{figure}
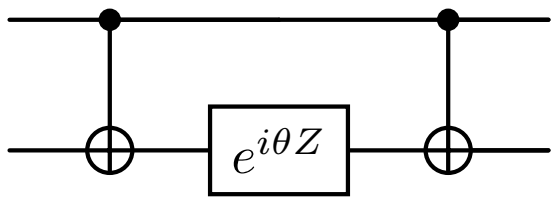

The calculation of the regulated correlators on the quantum computer made use of the same Trotterized time evolution operator as the tensor network calculations. Implementing this unitary requires compiling the individual unitaries in the Trotter decomposition into the native gateset of the quantum hardware.
For example, the two-site terms can be implemented using the circuit shown in Fig.~\ref{fig:ZZCircuit}.

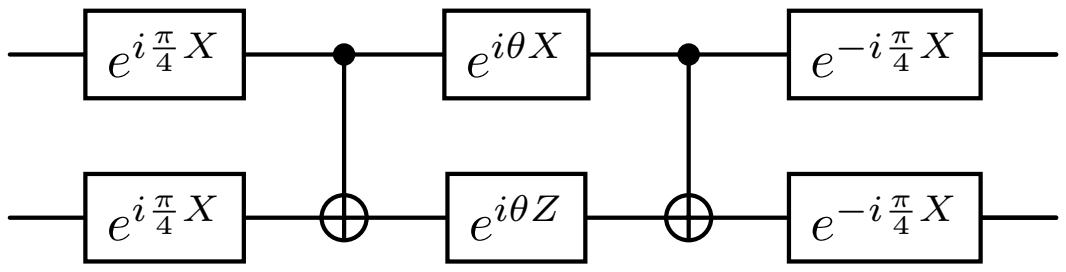
\begin{figure}
    \centering
    \begin{quantikz}
       &\gate{e^{i \frac{\pi}{4}X}}&\ctrl{1}&\gate{e^{i\theta X}}&\ctrl{1}&\gate{e^{-i \frac{\pi}{4}X}}&\qw\\
       &\gate{e^{i \frac{\pi}{4}X}}&\targ{}&\gate{e^{i\theta Z}}&\targ{}&\gate{e^{-i \frac{\pi}{4}X}}&\qw
    \end{quantikz}
    \caption{Circuit to implement $e^{i \theta (X_1 X_2 + Y_1 Y_2)}$}
    \label{fig:circXX}
\end{figure}

\begin{figure}
    \centering
    \begin{quantikz}
       &\gate{e^{-i \frac{\pi}{4}Y}}&\ctrl{1}&\gate{e^{\mp i\frac{\pi}{4} Y}}&\ctrl{1}&\gate{e^{i \frac{\pi}{4}Y}}&\qw\\
       &\gate{e^{i \frac{\pi}{4}X}}&\targ{}&\gate{e^{\pm i\frac{\pi}{4}Z}}&\targ{}&\gate{e^{-i \frac{\pi}{4}X}}&\qw
    \end{quantikz}
    \caption{Circuit to implement $e^{\pm i \frac{\pi}{4} (X_1 Y_2 - Y_1 X_2)}$}
    \label{fig:circXY}
\end{figure}
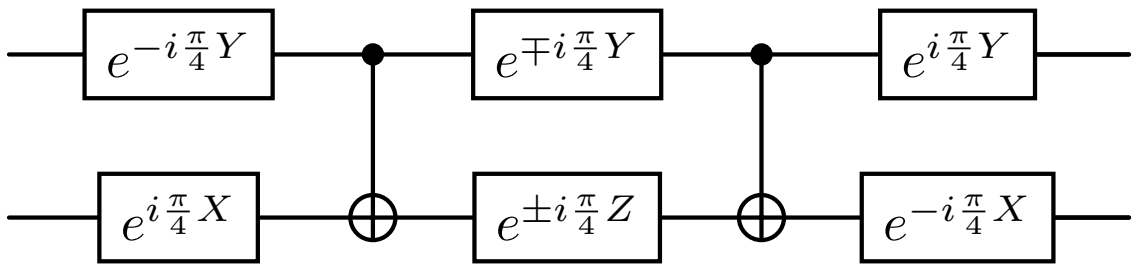

The kinetic term can be efficiently implemented using the XYZ decomposition, which takes advantage of using the commutation relations of higher-weight Pauli operators to build shallow circuits~\cite{Algaba:2023enr} that outperform a direct Pauli decomposition. Specifically, we will make use of the identity
\begin{equation}
    e^{i\frac{\pi}{4}(X_0 Y_1 - Y_0 X_1)}(X_1 X_2 + Y_1 Y_2)e^{-i\frac{\pi}{4}(X_0 Y_1 - Y_0 X_1)} = X_0 Z_1 X_2 + Y_0 Z_1 Y_2 \ \ \ .
\end{equation}
The two-qubit unitaries that we need can be implemented with the circuits shown in Fig.~\ref{fig:circXX} and Fig.~\ref{fig:circXY}.
These circuits let us implement the unitary $ e^{i \theta h_n}$ with a circuit of CNOT depth $6$. 
With a careful ordering of terms, we can cancel the $e^{\pm i\frac{\pi}{4}(X_0 Y_1 - Y_0 X_1)}$ terms between different hopping terms in the Hamiltonian. 
Explicitly, this circuit decomposition allows us to implement the Trotterized time evolution operator in Eq.~\eqref{eq:TrotterDecomp} with a CNOT depth of $12$ assuming a linear connectivity of the qubits.

\subsection{Computation of Time-Ordered Correlators}
\label{sec:corr_comp}

\begin{figure}
    \centering
    \includegraphics[width=\linewidth]{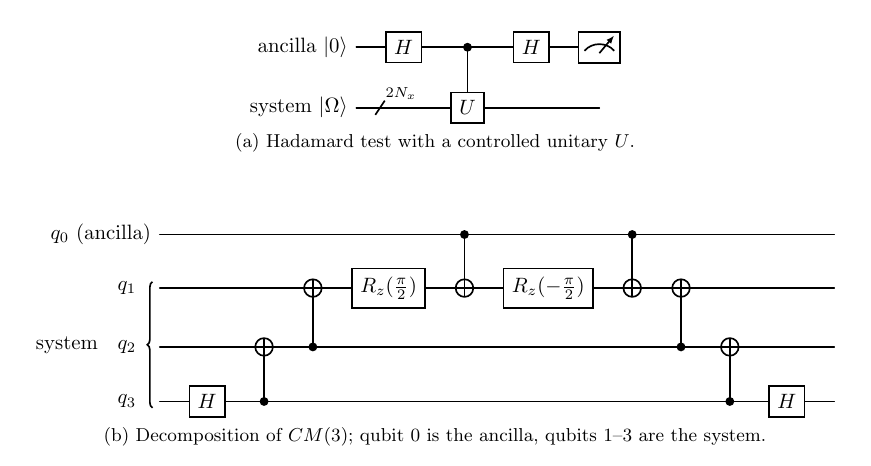}
    \caption{Quantum circuits used to compute time-ordered correlators. The upper circuit is the Hadamard test used to compute the real component of a time-ordered correlator. The lower circuit implements $CM(3)$.}
    \label{fig:HadamardCircuits}
\end{figure}

Time-ordered correlators can be computed on a quantum computer by using the Hadamard test to convert time-ordered correlators into equal-time correlators~\cite{Ortiz:2000gc,Somma:2001kjh,Pedernales:2014izf}. The circuit for the Hadamard test is shown in Fig.~\ref{fig:HadamardCircuits}. The Hadamard test allows one to extract the real component of a controlled unitary $U$ by measuring the Pauli $Z$ operator on an ancilla qubit. 
A quantum computer can only return expectation values of operators that are measured at the end of a circuit, so the overlap $\bra{\Omega}U\ket{\Omega}$ of a state with a time-evolved copy of itself is not directly accessible. The Hadamard test solves this by preparing the system in a superposition of $\ket{\Omega}$ and $U\ket{\Omega}$, with the two branches labeled by the state of an additional qubit called the ancilla.
Explicitly, the ancilla is initialized in $\ket{0}$ and a Hadamard gate, $H_0 = \frac{1}{\sqrt{2}}(X_0 + Z_0)$, is applied to it. The unitary $U$ is then applied to the system only when the ancilla is in the state $\ket{1}$. This operation is denoted by $CU = \ket{0}\bra{0}\otimes \1 + \ket{1}\bra{1}\otimes U$. After this controlled operation, the state of the quantum computer is
\begin{equation}
    CU\, H_0 \left(\ket{0}\otimes\ket{\Omega}\right) = \frac{1}{\sqrt{2}}\left(\ket{0}\otimes\ket{\Omega} + \ket{1}\otimes U\ket{\Omega}\right) \ \ \ .
\end{equation}
At this point, the information about $\bra{\Omega}U\ket{\Omega}$ is stored in the relative phase between the two ancilla states, which a measurement of $Z_0$ cannot see. A second Hadamard gate on the ancilla converts this relative phase into a difference of probabilities,
\begin{equation}
    H_0\, CU\, H_0 \left(\ket{0}\otimes\ket{\Omega}\right) = \frac{1}{2}\ket{0}\otimes\left(\1 + U\right)\ket{\Omega} + \frac{1}{2}\ket{1}\otimes\left(\1 - U\right)\ket{\Omega} \ \ \ .
\end{equation}
The probabilities of measuring the ancilla in $\ket{0}$ or $\ket{1}$ are $P_{0,1} = \frac{1}{2}\left(1 \pm \text{Re}\bra{\Omega}U\ket{\Omega}\right)$, and therefore
\begin{equation}
    \langle Z_0 \rangle = P_0 - P_1 = \text{Re}\bra{\Omega}U\ket{\Omega} \ \ \ .
    \label{eq:HadamardReal}
\end{equation}
The imaginary component is obtained by inserting the phase gate $S_0 = \ket{0}\bra{0} + i\ket{1}\bra{1}$ on the ancilla before the final Hadamard gate. This multiplies the $\ket{1}$ branch by $i$ and gives $\langle Z_0 \rangle = -\text{Im}\bra{\Omega}U\ket{\Omega}$. In this way, a complex amplitude is obtained from the average of $\pm 1$ outcomes of a single-qubit measurement repeated over many shots. Note that the time evolution and the operator insertions only appear inside $U$, so all of the complexity of the time-ordered correlator is moved into the controlled unitary, and the measurement at the end of the circuit is always a single-qubit $Z_0$ measurement.

To compute a time-ordered correlator given by
\begin{equation}
    G = \bra{\Omega}\prod_n \left(e^{-i H t_n} M_{i_n}(x_n) \right) \ket{\Omega} \ \ \ ,
\end{equation}
we will apply the Hadamard test to the unitary
\begin{equation}
    U = \prod_n e^{-i H t_n} M_{i_n}(x_n) \ \ \ ,
\end{equation}
where
\begin{equation}
    M_i(x) = \eta(x) + (-1)^i \eta^\dagger(x)    \, ,
\end{equation}
with the system qubits initialized in the vacuum state $\ket{\Omega}$. Note that because the system qubits are initialized in the vacuum state, the controlled version of $U$ only requires controls to be placed on the $M_{i_n}(x_n)$ operators. 
With the Jordan-Wigner encoding, this corresponds to applying a controlled $X_n \left(\prod_{0<n'<n} Z_{n'}\right)$ or controlled $Y_n \left(\prod_{0<n'<n} Z_{n'}\right)$. In the following discussion, the qubit at position $0$ will be used as the control qubit in the Hadamard test, and the qubits at $1,2,\dots, 2N_x$ will be used to represent the state of the system. Using the identity,
\begin{equation}
    i X_n \left(\prod_{0<n'<n} Z_{n'}\right) = e^{i\frac{\pi}{2} X_n \left(\prod_{0<n'<n} Z_{n'}\right)} \ \ \ ,
\end{equation}
the controlled version of the Majorana operator can be written as
\begin{equation}
    CM(x) = e^{i\frac{\pi}{2} X_n \left(\prod_{0<n'<n} Z_{n'}\right)(1-Z_0)/2}
\end{equation}
This can be implemented using the standard decomposition into a chain of CNOTs going from qubit $n$ to qubit $1$, applying an $X$ rotation on qubit $1$ controlled by qubit $0$, and then undoing the CNOT chain. An example implementation of $CM(3)$ is shown in Fig.~\ref{fig:HadamardCircuits}. 

\subsubsection{Improved Implementation}
The above approach computes correlators of Majorana operators by encoding the correlation function onto a single external qubit. This maps a single time-ordered correlation function onto an individual circuit. It is possible to extract more correlators from a single circuit by measuring the correlation of the external qubit with operators defined within the system~\cite{Kokcu:2023vwg}. For certain correlation functions, this can dramatically decrease the number of circuits that need to be run.

As an explicit example, consider the following interpolating operator for the two-nucleon system
\begin{equation}
    \mathbb{D}(n) = M_0(2n) M_0(2n+1) \ \ \ . 
\end{equation}
It is important to note that $\mathbb{D}$ is not the same operator as the fermion bilinear previously introduced, namely $\calD$.
The correlators are related by $\bra{0}\mathbb{D}(n)e^{-iHt}\mathbb{D}(0)\ket{0} = -\bra{0}\calD(t,n)\calD^\dagger(0,0)\ket{0}$, and we can write Eq.~\eqref{eq:latt_CL} as
\begin{equation}
         C_{L}^{(T,\Delta t)}(E,P;\epsilon,a)
    =
    -i \Delta t\sum_{j=0}^{N_t} w_j e^{iE t_j-\epsilon t_j}
      \sum_{n=0}^{N_x-1} e^{-iPna}
      \bra{0} \mathbb{D}(n) e^{-i H t_j} \mathbb{D}(0) \ket{0} \ \ \ .
\end{equation}
Note that this function also has a pole at the deuteron's binding energy, allowing one to extract it as well.
Using the approach described in the previous section, the number of required circuits is given by $2 N_x n_t$ where $N_x$ is the number of lattice points and $n_t$ is the number of time points sampled. This approach involves doing two controlled applications of the deuteron operator, one before the time evolution and one after. If instead we only apply a controlled deuteron operator and perform time evolution, then we can extract time-ordered correlators by measuring the correlation of the control qubit with $\mathbb{D}(x)$.
Explicitly, the state we prepare on the quantum computer is
\begin{align}
    \ket{\psi} & = H_{0}e^{-i H t} CM(1) \, CM(0) \, H_{0} \left( \ket{0} \otimes \ket{\Omega} \right) \nonumber \\
    & = H_{0} \frac{1}{\sqrt{2}} \left( \ket{0} \otimes \ket{\Omega} + \ket{1} \otimes e^{-i H t} \left[i M_0(1)\right] \left[i M_0(0)\right] \ket{\Omega}\right) \nonumber \\
    &= \frac{1}{2} \ket{0} \otimes \left( \1 + V \right) \ket{\Omega} + \frac{1}{2} \ket{1} \otimes \left(\1 - V \right) \ket{\Omega} \ \ \ , \qquad V \equiv e^{-i H t} \mathbb{D}(0) \ \ \ ,
\end{align}
where the first qubit register is the ancilla qubit and $\Omega$ is the vacuum state of the theory.
Each controlled Majorana operator applies $iM_0$ to the $\ket{1}$ branch, and the resulting factor of $i^2 = -1$ is cancelled by anticommuting $M_0(1)$ past $M_0(0)$.
Note that for this theory, $\ket{\Omega}$ is the all-zero state.
Because $\mathbb{D}(x)$ is anti-Hermitian, the operator measured on the system qubits is the Hermitian Pauli string
\begin{equation}
    \mathcal{O}(x) \equiv i\,\mathbb{D}(x) = Y_{2x+1} X_{2x+2} \ \ \ .
\end{equation}
Once the state $\ket{\psi}$ is prepared on the quantum computer, we can extract the correlation function from
\begin{align}
    \bra{\psi}Z_0 \mathcal{O}(x)\ket{\psi} & = \frac{1}{4}  \bra{\Omega}\left( 1 + V^\dagger\right)\mathcal{O}(x) \left( 1 + V\right)\ket{\Omega} - \frac{1}{4}  \bra{\Omega}\left( 1 - V^\dagger\right)\mathcal{O}(x) \left( 1 - V\right)\ket{\Omega} \nonumber \\
    & = \frac{1}{2}\bra{\Omega}\mathcal{O}(x) V\ket{\Omega} + \frac{1}{2}\bra{\Omega}V^\dagger \mathcal{O}(x)\ket{\Omega} \nonumber \\
    & = \text{Re}\left(i\bra{\Omega} \mathbb{D}(x) e^{-i H t} \mathbb{D}(0) \ket{\Omega} \right) \nonumber \\
    & = \text{Im}\left(\bra{0} \calD(t,x) \calD^\dagger(0,0) \ket{0} \right) \ \ \ ,
\end{align}
where the third line uses that $\mathcal{O}(x)$ is Hermitian, and the last line uses the relations between $\mathbb{D}$ and $\calD$ given above.
Inserting the phase gate $S_0$ before the final Hadamard gate replaces $V \to iV$, and the same measurement then gives $\text{Re}\bra{0} \calD(t,x) \calD^\dagger(0,0) \ket{0}$.
Note that because the $\mathcal{O}(x)$ operators commute with each other, it is possible to measure all of them simultaneously. This allows us to reduce the number of required circuits to compute the momentum space correlators down to $2n_t$. Note that a similar approach can be applied to compute the nucleon correlators. Commutation relations can be used to move all Jordan-Wigner strings to the left and multiply them by the vacuum. This lets the nucleon correlators be written as correlation functions of Pauli operators on different sites, which commute and can be measured in parallel.

\subsection{Error Mitigation}
\label{sec:error}
\begin{figure}
    \centering
    \includegraphics[width=\linewidth]{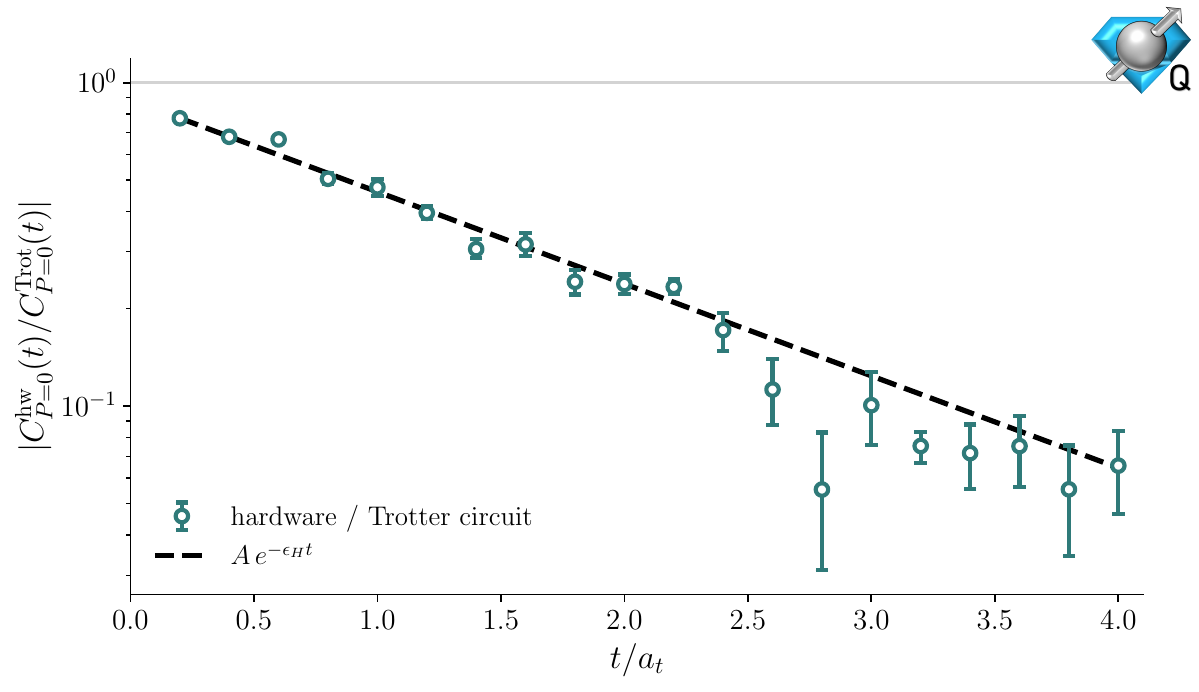}
    \caption{The ratio of the $P=0$ deuteron correlator on an $N_x=22$ lattice computed on a quantum computer to the classical prediction. $A$ and $\epsilon_H$ were computed using the results of the first two time steps. In this calculation, $\Delta t = 0.2a_t$ and $a_tV=-5$.}
    \label{fig:L22Ratio}
\end{figure}

Existing quantum computers suffer from inherent noise and gate errors. Extracting observables from them requires mitigation of these errors. Decoherence renormalization~\cite{Urbanek:2021oej,Farrell:2023fgd,Farrell:2024fit,Ciavarella:2024lsp} and self-mitigating circuits~\cite{ARahman:2022tkr} have enabled the successful implementation of deep quantum circuits. In these approaches, the noise on the hardware is often modeled as a completely depolarizing error channel~\cite{Nielsen:2012yss}. If we denote the unitary that applies a single Trotter step by $U$ and the density matrix of the system by $\rho$, then after a single Trotter step, the density matrix of the quantum computer becomes
\begin{equation}
    \mathcal{E}(\rho) = \lambda U \rho U^\dagger + (1-\lambda) \frac{\mathbf{1}}{2^n}
\end{equation}
where $n$ is the number of qubits and $\lambda$ is a parameter that describes the strength of the depolarizing channel for a single Trotter step. After $n_t$ Trotter steps, the state of the quantum computer is 
\begin{equation}
    \rho_{QC} = \lambda^{n_t} U^{n_t} \rho U^{\dagger \ n_t} + (1-\lambda^{n_t}) \frac{\mathbf{1}}{2^n} \ \ \ .
\end{equation}
In the quantum circuits that we are using to compute the correlation functions, the correlators correspond to products of Pauli $Z$ operators. Under this noise model, the expectation of this operator, $\langle Z \rangle_N$, is related to the noiseless expectation value, $\langle Z \rangle_I$, by
\begin{equation}
    \langle Z \rangle_N = \lambda^{n_t} \langle Z \rangle_I \ \ \ .
\end{equation}
Quantum computers also suffer from measurement errors~\cite{Nachman:2019zfw} in addition to the errors that occur during the computation. In the computations performed in this work, twirled readout extinction of errors (TREX)~\cite{Berg:2020ibi} was used to mitigate the measurement errors. With this mitigation strategy, measurement errors turn into a rescaling of operators. With measurement errors included and the circuit errors modelled as a completely depolarizing noise channel, expectation values, $\langle Z \rangle_N$, measured on the quantum computer are related to the noiseless expectation value, $\langle Z \rangle_I$, by
\begin{equation}
    \langle Z \rangle_N = A \lambda^{n_t} \langle Z \rangle_I \ \ \ .
\end{equation}
Under this noise model, the circuits for the real and imaginary parts of the correlator will give expectation values damped with the same factor. Therefore, the correlators extracted from a noisy quantum computer are related to the exact correlator by
\begin{equation}
    \bra{0} \mathbb{D}(n) U^{n_t} \mathbb{D}(0)\ket{0}_N = A e^{-\epsilon_H \Delta t n_t} \bra{0} \mathbb{D}(n) U^{n_t} \mathbb{D}(0)\ket{0} \ \ \ ,
    \label{eq:eps_H_v0}
\end{equation}
where $\Delta t$ is the Trotter step size, and $\epsilon_H = - \frac{1}{\Delta t}\log(\lambda)$.
If we then Fourier transform the spacetime correlators that we obtain from the noisy quantum computer, we find that the correlator in energy space is given by
\begin{equation}
    G_N(\omega + i \epsilon) = A \sum_{n,n_t} e^{i p n + i (\omega+ i\epsilon + i\epsilon_H) \Delta t n_t} \bra{0} \mathbb{D}(n) U^{n_t} \mathbb{D}(0)\ket{0} \ \ \ ,
\end{equation}
The effect of the errors on the quantum computer is to enhance $\epsilon$ by $\epsilon_H$ with an overall rescaling of the correlators by $A$. 
These errors can therefore be mitigated by determining $A$ and $\epsilon_H$ and subtracting off this enhancement. Note that if one attempts to take $\epsilon < \epsilon_H$, contributions from the long evolution times become exponentially enhanced. Therefore, the hardware noise effectively sets a minimal $\epsilon$ that can be used in the evaluation of correlators. For the systems considered in this work, it is always possible to simulate the evolution after only two Trotter steps classically. Therefore, we can compute the spacetime correlators for the first two Trotter steps classically and on a quantum computer. $A$ and $\epsilon_H$ can be extracted from 
\begin{align}
    r_1 &= \abs{\frac{\sum_n e^{i pn} \bra{0} \mathbb{D}(n) U \mathbb{D}(0)\ket{0}_N}{\sum_n e^{i pn} \bra{0} \mathbb{D}(n) U \mathbb{D}(0)\ket{0}}} \nonumber \\
    r_2 &= \abs{\frac{\sum_n e^{i pn} \bra{0} \mathbb{D}(n) U^2 \mathbb{D}(0)\ket{0}_N}{\sum_n e^{i pn} \bra{0} \mathbb{D}(n) U^2 \mathbb{D}(0)\ket{0}}}\nonumber \\
    \epsilon_H &= \frac{1}{\Delta t} \log \left( \frac{r_1}{r_2}\right) \nonumber \\
    A &= \frac{r_1^2}{r_2} \ \ \ .
    \label{eq:epsHextract}
\end{align}
Fig.~\ref{fig:L22Ratio} shows the ratio of the deuteron correlator computed on hardware to the classically simulated value. $A$ and $\epsilon_H$ were computed using Eq.~\eqref{eq:epsHextract}. This figure demonstrates that the hardware results are consistent with the error model described above.

Additionally, one can take advantage of the structure of the circuits to further reduce the size of the uncertainties. Due to the limited lightcone of the circuit, we have
\begin{equation}
    \bra{0} \mathbb{D}(n) U^{n_t} \mathbb{D}(0)\ket{0} = 0 \ \ \ , 
\end{equation}
unless $-(2n_t - 1) \le n \le 2n_t$, with $n$ taken modulo $N_x$. This light cone is asymmetric because the first-order Trotter step applies the even and odd bonds in a fixed order. Therefore, one can assume $\bra{0} \mathbb{D}(n) U^{n_t} \mathbb{D}(0)\ket{0} = 0$ for these spacetime coordinates, and use the quantum computer results for the spacetime points that lie inside the lightcone. 

\subsection{Quantum Simulations}
\label{sec:quantum_sim}
\begin{figure}
    \centering
    \includegraphics[width=\linewidth]{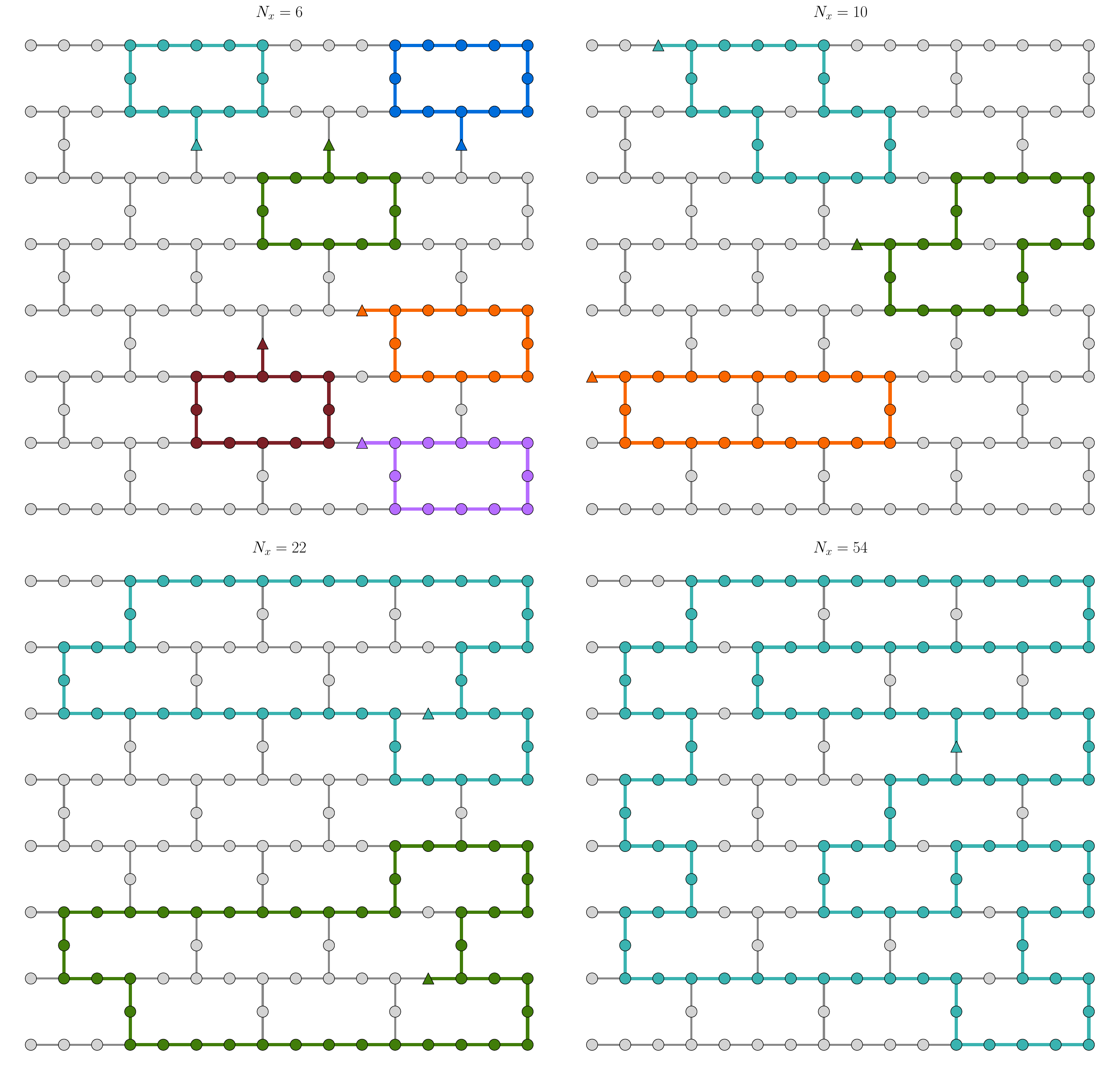}
    \caption{Assignment of qubits onto the {\tt ibm\_boston} quantum computer. The triangular qubits were used as the ancilla qubit in the Hadamard test. The gray qubits were not used in the simulations performed. The colored circle qubits show the qubits used to represent the state of the system.}
    \label{fig:qubit_assignment}
\end{figure}
Simulations were performed on IBM's superconducting quantum computers as a demonstration of the RESOs workflow~\cite{Briceno:2020rar,Briceno:2023xcm,Carrillo:2024chu,Burbano:2025pef}. Calculations were run for $N_x=6$ and $N_x=10$, $N_x=22$ and $N_x=54$ lattices on {\tt ibm\_boston}.  All quantum simulations were run using $a_t V=-5$. These calculations were performed using a Trotter step size of $\Delta t = 0.2 a_t$ and $20$ Trotter steps. The qubit assignments are shown in Fig.~\ref{fig:qubit_assignment}. Note that multiple copies of the smaller lattices can fit on the chip. This was used to parallelize runs of these system sizes and obtain larger statistics. Errors were mitigated using an XY4 dynamical decoupling sequence~\cite{Viola:1998jx,Viola:1998gg,Ezzell:2022uat}, Pauli twirling~\cite{Knill:2004vlm,Wallman:2015uzh}, TREX~\cite{Berg:2020ibi}, and the techniques described in Section~\ref{sec:error}. $12$ Pauli twirls were used with $2000$ shots each. Statistical errors were estimated using a bootstrap. In these numerical computations, we use the finite-time discretized estimator
\begin{align}
     C_{L}^{(T,\Delta t)}(E,P;\epsilon,a)
    = i\sum_{j=0}^{N_t} e^{iE t_j-\epsilon t_j}
      w_j \sum_{x=0}^{L-a} e^{-iPx}
      \langle 0|\calD(t_j,x)\calD^\dagger(0,0)|0\rangle_L\, .
\end{align}
Here $j$ labels the measured time slices, $t_j=j\Delta t$, and $T=N_t\Delta t$ is the largest real time reached by the circuit. The Trotter step $\Delta t$ is therefore both the separation between adjacent measurements and the time interval used in the numerical Fourier transform.  The integration weight $w_j$ is proportional to this interval.~\footnote{We use Simpson's rule to define these weights.}

\begin{figure}
     \centering
     \includegraphics[width=\linewidth]{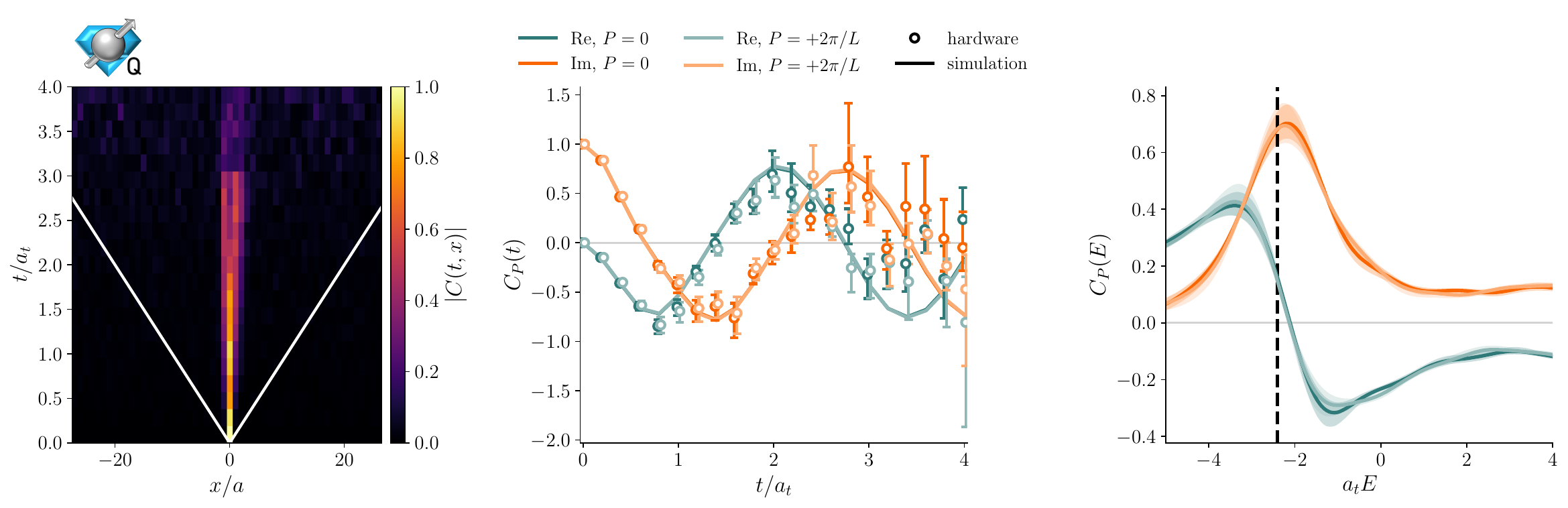}
     \caption{The left panel shows the deuteron two-point function computed on {\tt ibm\_boston} as a function of space and time. The white lines show the lightcone of the quantum circuit used to perform the simulation. The center panel shows the error-mitigated deuteron correlator as a function of time for $P=0$ and $P=\frac{2\pi}{L}$. The right panel shows the correlator as a function of energy with $a_t \epsilon = 1$. This calculation used twenty Trotter steps with $\Delta t = 0.2 a_t$. The vertical dashed line is at the deuteron bound state energy.}
     \label{fig:L54Correlator}
\end{figure}

The deuteron correlator computed on a $N_x=54$ lattice is shown in Fig.~\ref{fig:L54Correlator} with $a_t \epsilon= 1$. The hardware results are consistent with the classical simulations throughout this simulation. While it is not the goal of these calculations, the deuteron correlator has a pole at the bound-state energy. In principle, this could be extracted from the peak of the correlation function computed on hardware. Note that Trotterization errors shift the location of the pole, and a precise extraction would require a $\Delta t \rightarrow 0$ extrapolation. As discussed in Section~\ref{sec:analytic_results}, the scattering phase shift can be obtained from this correlator. 
\begin{figure}
    \centering
    \includegraphics[width=\linewidth]{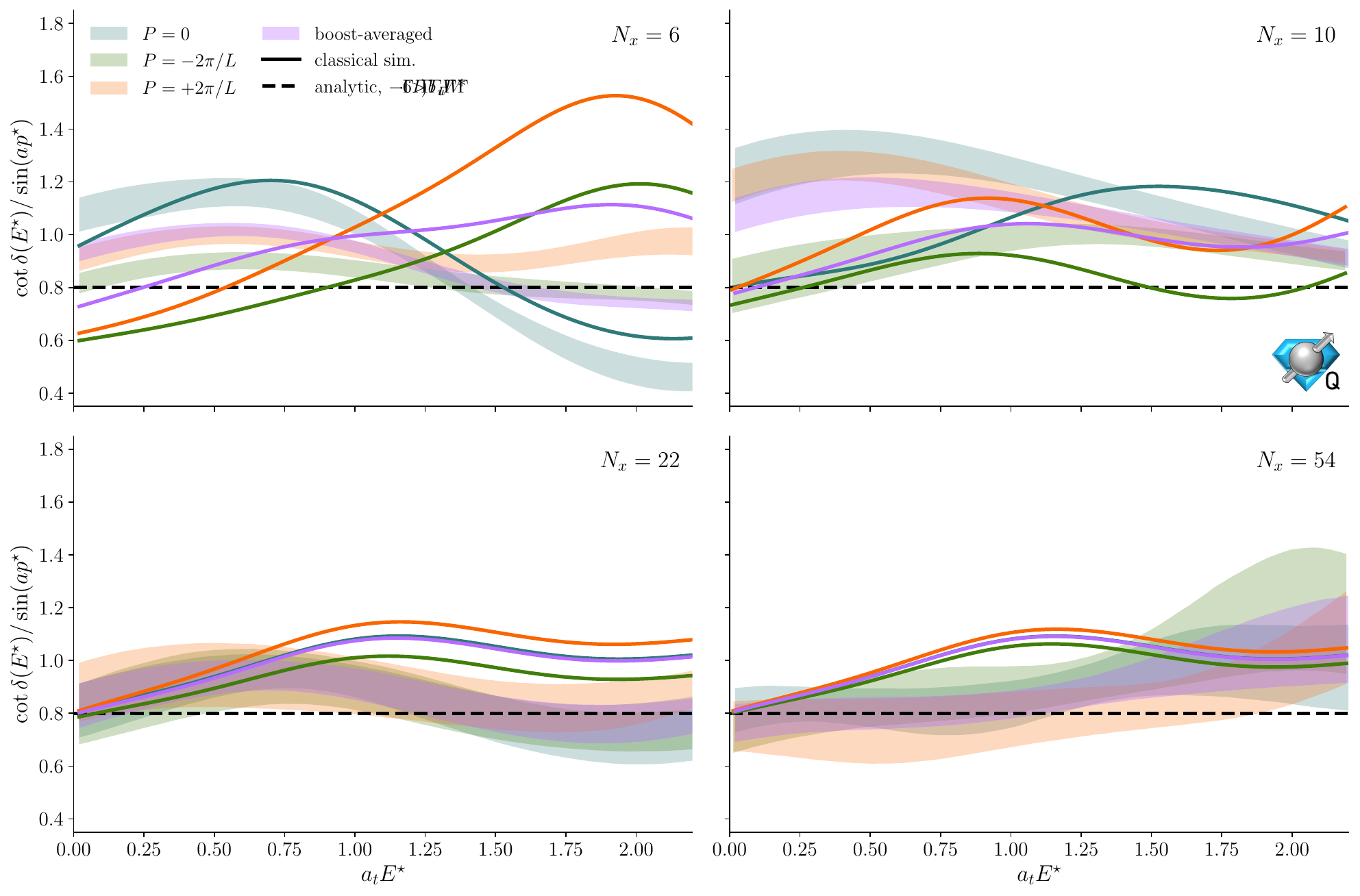}
    \caption{The quantity $\cot\delta(E^\star)/\sin(ap^\star)$ extracted from deuteron correlators measured on {\tt ibm\_boston} for lattices with $N_x = 6$, $10$, $22$, and $54$ sites. The shaded bands are the $68\%$ bootstrap confidence intervals of the error-mitigated hardware results for total momentum $P = 0$ (cyan), $P = -2\pi/L$ (green), and $P = +2\pi/L$ (orange). The violet band is the boost-averaged result, obtained by averaging the three momentum channels at each value of $a_t E^\star$. The solid lines of the same colors were computed by classical simulation of the noiseless Trotterized circuits, using the same Fourier transform as the hardware data. The black dashed line is the analytic result $-4K/V$.}
    \label{fig:cotdeltaLscan}
\end{figure}

Fig.~\ref{fig:cotdeltaLscan} shows the scattering phase shifts computed on {\tt ibm\_boston} at different system sizes. 
In the classical simulations, the spread between the three momentum channels decreases with the volume. Part of this spread is the finite-volume dependence on the boost, which differs between the $P = 0$ and $|P| = 2\pi/L$ channels. 
The remainder is the difference between the $P = +2\pi/L$ and $P = -2\pi/L$ channels. 
Without Trotter error, these two channels are identical by reflection symmetry. 
However, the first-order Trotter step used here applies the even and odd bonds in a fixed order, and a reflection about the source exchanges these two layers. 
Therefore, the difference between the $\pm 2\pi/L$ channels is entirely a Trotter artifact. 
This asymmetry is also present in the circuits run on the quantum computer, and averaging over the boosts largely cancels it. 
After boost averaging, the simulated curves for $N_x = 22$ and $N_x = 54$ are nearly identical.

On the hardware, boost averaging also reduces the statistical uncertainty. The $68\%$ confidence intervals of the boost-averaged results are $25\%$ to $35\%$ narrower than those of the individual channels. This is less than the factor of $\sqrt{3}$ expected for independent samples, because the three channels are computed from the same set of measurements. At $N_x = 54$, the differences between hardware channels are dominated by noise that the average reduces. However, boost averaging cannot remove an error that is common to all three channels. For $N_x = 22$ and $N_x = 54$, the boost-averaged hardware results lie below the boost-averaged simulation at intermediate energies. This indicates residual errors that are not removed by the error mitigation. Regardless, for these volumes, the phase shift computed on quantum hardware is consistent with the expected classical simulation and the infinite-volume prediction at small energies.

%% file: conclusion.tex
\section{Conclusion \& Outlook}
\label{sec:conclusion}

This work provides the technical foundation for the first quantum-hardware implementation of RESOs reported in Ref.~\cite{Briceno:2026hbx}. We considered the simplest nontrivial target, the parity-even phase shift of a one-dimensional analog of pionless EFT, for which the finite-volume, discretized theory can be solved exactly, as shown in Sec.~\ref{sec:analytic_results}. These results were complemented with classical simulations, presented in Sec.~\ref{sec:tensor}. 

These complementary studies allowed us to separate the different sources of systematic error in our quantum hardware results, presented in Sec.~\ref{sec:quantum}, which we estimate to be approximately $25\%$. This error is largely due to two correlated factors. The first is quantum hardware noise which increases with Trotterization steps. The second is the finite $N_t$ number of time evolutions.

Given the universality of the RESOs procedure, there are countless extensions of this work. Here we highlight some immediate possible applications and necessary extensions of this work. First, the relation between the correlator and the phase shift used here relies on the vanishing of the principal-value contributions, which is special to this theory. In general, one needs four-point functions followed by the LSZ reduction~\cite{Carrillo:2024chu}, which require multiple controlled insertions and efficient methods for evaluating multi-time correlators~\cite{Ortiz:2000gc,Somma:2001kjh,Pedernales:2014izf,Roggero:2018hrn,Rall:2020rsu,Kokcu:2023vwg,Wang:2025ojn}. Second, the tensor-network methodology developed here can be applied to one-dimensional relativistic and gauge theories, where particle number is not conserved, and can serve as a benchmark for future RESOs calculations of inelastic processes. Third, processes with external currents, such as virtual Compton scattering~\cite{Briceno:2020rar,Carrillo:2024chu}, connect RESOs to ongoing efforts to access partonic structure on quantum computers~\cite{Mueller:2019qqj,Lamm:2019uyc,Kreshchuk:2020dla,Echevarria:2020wct,Li:2021kcs,Qian:2021jxp,Grieninger:2024cdl,Chen:2025zeh,Zou:2026cfk,Ji:1996nm}.

\begin{acknowledgments}
This work was partly supported by the Laboratory Directed Research and Development Program of Lawrence Berkeley National Laboratory under U.S. Department of Energy Contract No. DE-AC02-05CH11231. It was also partly supported by the US Department of Energy, Office of Science, National Quantum Information Science Research Centers, Quantum Systems Accelerator (Award No. DE-SCL0000121) and partially through Quantum Information Science Enabled Discovery (QuantISED) for High Energy Physics (KA2401032).
This research used resources of the National Energy Research
Scientific Computing Center, a DOE Office of Science User Facility
supported by the Office of Science of the U.S. Department of Energy
under Contract No. DE-AC02-05CH11231 using NERSC award
NERSC DDR-ERCAP0038362. This work was also partly supported by the University of California, Berkeley Research Opportunity Program, and the Alfred P. Sloan Research Fellowship (Grant No.~FG-2025-24065).
The work at the University of Maryland was supported by the U.S. Department of Energy (DOE), Office of Science, Office of Nuclear Physics (award no. DE-SC0026067) and Maryland Center for Fundamental Physics, Department of Physics, and College of Computer, Mathematical, and Natural Sciences at the University of Maryland. The authors acknowledge the use of Claude Opus 5 in the formatting of the plots in this paper, and the use of ChatGPT Astra for resolving errors in analysis codes. 
\end{acknowledgments}